\documentclass[11pt]{article}
\usepackage[utf8]{inputenc}
\usepackage[T1]{fontenc}
\usepackage{lmodern}
\usepackage{amsmath,amsfonts,amssymb,amsthm}
\usepackage{booktabs}
\usepackage[margin=1in]{geometry}
\usepackage{microtype}
\usepackage{setspace}
\usepackage{graphicx}
\usepackage{caption}
\usepackage{enumitem}
\usepackage{makecell}
\usepackage{algorithm}
\usepackage[noend]{algcompatible}

\usepackage[round]{natbib}
\setcitestyle{aysep={}}
\usepackage{xcolor}
\usepackage{url}
\makeatletter
\g@addto@macro{\UrlBreaks}{\UrlOrds}
\makeatother
\usepackage[hyperfootnotes=false]{hyperref}
\hypersetup{colorlinks=true,linkcolor=blue!55!black,citecolor=black,urlcolor=blue!55!black}
\hypersetup{pdfauthor={Qian Tang, Zhiwei Tong, Boxiang Wang},pdftitle={A Predictive Sign-Aligned Frequency-Severity Model for Insurance Losses}}
\newtheorem{theorem}{Theorem}[section]
\newtheorem{lemma}{Lemma}[section]
\newtheorem{corollary}{Corollary}[section]

\numberwithin{equation}{section}

\allowdisplaybreaks

\title{A Predictive Sign-Aligned Frequency-Severity Model\\for Insurance Losses}
\author{Qian Tang$^{1}$, Zhiwei Tong$^{2}$, and Boxiang Wang$^{2}$\\[1ex]
{\small $^{1}$School of Statistics, University of Minnesota, Minneapolis, MN, USA}\\
{\small $^{2}$Department of Statistics and Actuarial Science, The University of Iowa, Iowa City, IA, USA}}
\date{}

\begin{document}
\maketitle

\begin{abstract}
Insurers that use predictive models in ratemaking may be asked by regulators to explain why a covariate should increase or decrease the claim frequency and the claim severity. This is particularly challenging for climate-related losses, as extreme weather events are becoming more frequent and more severe, yet limited loss data make accurate estimation difficult. It is standard practice to estimate the frequency and severity components separately. However, doing so may yield estimated coefficients of a covariate in the two components that contradict the underlying physical mechanism or established studies of the loss, and regulators may challenge such results. We propose the sign-aligned frequency-severity (SAFE) model, which maintains the frequency-severity framework and is both transparent and reproducible, while also accommodating directional knowledge. Before the model is fitted, the user specifies whether a covariate is expected to have the same sign or opposite signs in the frequency and severity components. We call this the expected sign relationship, and the model is estimated with a sign-aligned penalty on the pairs of coefficients that contradict it. The strength of the penalty is selected by cross-validation, which is purely data driven. We develop an efficient alternating minimization algorithm for model estimation and establish the stationarity of its accumulation points under suitable conditions. In our simulations, SAFE achieves smaller errors in both the coefficient estimates and the predicted losses than the frequency-severity model with the two components estimated separately, even when the expected sign relationships are partly wrong. In an application to property insurance losses, most of which arise from weather-related perils, SAFE removes a misaligned pair of coefficients and has significantly smaller prediction errors on the log scale than the frequency-severity model, XGBoost, and HDtweedie. Although both the method and the application are motivated by climate risk, SAFE also applies to general insurance losses.

\end{abstract}

\section{Introduction}\label{sec:intro}

Insurers need to explain the models that they use in ratemaking. When a rate filing relies on a predictive model, the regulator may ask the insurer for a rational explanation of why an increase in each predictor should increase or decrease the claim frequency or the claim severity, and the results of the model should be consistent with the expected direction \citep{naic2020predictive}. This guidance is developed for generalized linear models (GLMs) in personal automobile and home insurance, but it is meant to be transferable to other models and other lines of business. It is written for the review of a model that has already been fitted and does not address how the expected directions should enter the estimation. An insurer may end up with a model that fits the data well but contains coefficients going against the expected directions, which is difficult to defend in front of a regulator. Thus, there is a need for an estimation method that uses the expected directions in a transparent and reproducible way.

This need is pressing for climate-related losses. Climate change brings more frequent and more severe extreme weather events \citep{IPCC2022WGII}. These events damage homes, roads, and other infrastructure, causing great losses to society. Households with insurance recover from these losses better and faster than those without insurance \citep{kousky2019role}. However, most of the economic losses caused by extreme weather events are not covered by insurance, which is known as the protection gap \citep{ga22}. One reason for the gap is that insurers are concerned about the profitability of insuring climate-related losses. The loss data are also dominated by a few extreme events, so documented knowledge about the directions of the effects can complement the data. Thus, models for climate-related losses need to be both reliable and explainable.

For climate-related losses, insurers mainly rely on catastrophe models from third-party providers. These models are built on physical climate science and account for hazards, vulnerabilities, and exposures. However, they are complex, and their lack of interpretability limits their use for actuarial purposes, such as pricing insurance-linked securities and conducting climate stress tests. \citet{kousky2022understanding} provides a review of catastrophe models. On the other hand, GLMs are widely used by actuaries to model insurance losses, because they are simple and interpretable \citep{de2008generalized}. Two popular approaches are the frequency-severity model \citep{frees2014frequency} and the Tweedie compound Poisson model \citep{jorgensen1994fitting,zhang2013likelihood,qian2016tweedie,lian2023tweedie}. The frequency-severity model has two components. The frequency component models the number of claims with a count distribution, such as the Poisson distribution, and the severity component models the claim amounts with a continuous distribution, such as the gamma distribution. The Tweedie model, which works with the aggregate loss directly, can be viewed as a frequency-severity model whose two components are governed by a single set of coefficients. Under this model specification, all covariates affect the claim frequency and the claim severity in the same direction \citep{goldburd2020glm}. It therefore implicitly assumes the same sign for the coefficients in the frequency and severity components, and hence cannot accommodate a covariate such as a deductible, for which opposite effects are expected. In this paper, we consider the general frequency-severity model, which is widely used in property and casualty insurance. %

The expected directions in the two components determine whether the two coefficients of a covariate should have the same sign. For example, a recent study on Hurricane Sally showed that homes with wind-resistant roofs had fewer claims and less costly claims \citep{aldoicrir2025fortified}. In this example, the covariate affects the claim frequency and the claim severity in the same direction. Thus, the two coefficients in the frequency component and in the severity component are expected to have the same sign, which we call a \textit{same-sign relationship}. A covariate can also affect the claim frequency and the claim severity in opposite directions. An example from auto insurance is forward collision warning. It has been reported that vehicles with forward collision warning have fewer collision claims, but their claims are more costly, because the front sensors are expensive to repair \citep{hldi2023compendium}. Thus, the two coefficients of this covariate are expected to have opposite signs, which we call an \textit{opposite-sign relationship}. In both cases, we refer to the relationship as the \textit{expected sign relationship} of the covariate. Its specification requires little from the user, who only needs to state whether the two coefficients are expected to have the same sign or opposite signs and can leave their magnitudes and actual directions to the data. This is done before the model is fitted, based on loss studies such as the two above or the underlying physical mechanism. This basis for the specification is also the kind of justification that regulators ask for in reviewing a filed model. We say that the two estimated coefficients of a covariate are \textit{aligned} if they are consistent with its expected sign relationship, and \textit{misaligned} otherwise. However, it is standard practice to estimate the claim frequency and the claim severity separately, so the expected sign relationships are not used. As a result, the estimated coefficients of a covariate may be misaligned, and such estimates are hard to interpret and hard to justify in a model review. The objective of this paper is to use the expected sign relationships when estimating the frequency-severity model.

This objective is different from the one pursued in the literature on the dependence between the claim frequency and the claim severity. It is often assumed that the claim frequency and the claim severity are independent given the covariates, but this may not hold in practice, because both may depend on factors that are not among the covariates. This assumption has been relaxed by including the number of claims as a covariate in the model for the claim severity \citep{gschlossl2007spatial,frees2011predicting,garrido2016generalized} or by modeling the dependence with a copula \citep{czado2012mixed,kramer2013total,shi2015dependent}. A related study is \citet{frees2016multivariate}. These extensions concern the joint distribution of the number of claims and the claim amounts given the covariates. On the other hand, our focus is on expected sign relationships. An expected sign relationship concerns the signs of the two regression coefficients of a covariate, which is a separate issue. It can be right or wrong whether or not the claim frequency and the claim severity are dependent. Moreover, the models with dependence do not put any restriction on the signs of the coefficients of the two components, so they do not use the expected sign relationships either. Thus, what we propose in this paper is not a new model for the dependence, but rather a way to use the expected sign relationships in coefficient estimation.

One way to use the expected sign relationships is to encode them as constraints on the coefficients. However, since an expected sign relationship often comes from other studies or from the experience of other portfolios and may not hold for the data at hand, we encourage the estimated coefficients to be aligned instead of enforcing alignment.
 To achieve this, we use penalization, where a penalty is added so that the estimates favor a desired structure. Specifically, we add a \textit{sign-aligned penalty} to the negative log-likelihood of the frequency-severity model, and the penalty is positive only when a pair of coefficients is misaligned. The resulting method is called the sign-aligned frequency-severity (SAFE) model. The strength of the sign-aligned penalty is controlled by a tuning parameter, which lets the data decide to what extent the estimated coefficients are aligned. At one extreme the tuning parameter is zero, in which case the expected sign relationships are ignored and SAFE reduces to the standard frequency-severity model.

SAFE is designed to be objective, transparent, and reproducible, in line with what regulators look for in a model review. The expected sign relationships enter as an explicit input that can be documented, reviewed, and filed. Cross-validation selects the strength of the penalty, and anyone using the same data, input, candidate values of the tuning parameter, and random splits will obtain the same estimates. Since the fitted model keeps the form of a GLM, its coefficients are read in the usual way, and another fit without the expected sign relationships will show what difference the relationships make.

Incorporating expectations into data analysis is common in regulated actuarial work. For example, credibility procedures incorporate other relevant experience into the estimate for a risk \citep{asb2013credibility,buhlmann2005course}, and the Bornhuetter--Ferguson method incorporates an a priori expected loss into the reserve estimate, together with the reported losses \citep{bornhuetter1972actuary}. SAFE follows the same practice, and the only expectations it uses, the documented expected sign relationships, are qualitative.

When we select the tuning parameter of the sign-aligned penalty, the usual cross-validation (CV) is not reliable for two reasons. First, insurance losses, and climate-related losses in particular, have many zeros and a few extremely large values, so the CV error depends heavily on the random split of the data. Second, the tuning parameter determines how strictly the expected sign relationships are imposed, so it is important to identify its best value, but the candidate values often have close CV errors. Thus, we select the tuning parameter by the electoral college cross-validation \citep[EC-CV,][]{zhan2022profile}, which repeats the CV on many random splits and selects the value that wins on the most splits. For the optimization problem of SAFE, the objective function is not jointly convex in the coefficients of the two components, but it is convex in the coefficients of one component when those of the other component are fixed. We thus develop an alternating minimization algorithm. Each subproblem is solved by an accelerated proximal gradient method, whose update has a closed form. We also show that the objective value of the alternating minimization algorithm converges and that every accumulation point of its iterates is a stationary point under suitable conditions.

We examine SAFE in simulation studies and in a real data application. In our simulations, SAFE with correct expected sign relationships has smaller errors in the coefficients and in the predicted claim amounts on the log scale than the frequency-severity model. This is still true when the expected sign relationships are partly wrong. In the application, we analyze the property losses insured by the Wisconsin Local Government Property Insurance Fund (LGPIF), most of which arise from weather-related perils. In the frequency-severity model, the two estimated coefficients of the amount of insurance are misaligned. SAFE removes the misalignment. In addition, SAFE has smaller prediction errors than the frequency-severity model, XGBoost \citep{chen2016xgboost}, and HDtweedie \citep{qian2016tweedie}, and the differences are significant on the log scale.

 We have implemented SAFE in two efficient packages: the R package \texttt{SAFEPG}, which is available on CRAN at \url{https://CRAN.R-project.org/package=SAFEPG}, and a Python package with the same name, which is available on PyPI at \url{https://pypi.org/project/SAFEPG/}.

The rest of the paper is organized as follows. In Section~\ref{sec:model}, we review the frequency-severity model, introduce SAFE, and describe EC-CV. In Section~\ref{sec:algorithm}, we present the algorithm and its convergence. Section~\ref{sec:simu} contains the simulation studies, and Section~\ref{sec:real} contains the real data application. We conclude the paper in Section~\ref{sec:discussion}. Appendix~\ref{app:proofs} contains the technical proofs, and Appendix~\ref{app:lambda} contains the properties of the tuning parameter.

\section{Modeling framework} \label{sec:model}
In this section, we introduce the SAFE model. We first review the frequency-severity model in Section~\ref{sec:fs}, and then define the sign-aligned penalty in Section~\ref{sec:objective}. The tuning parameter of SAFE is selected by  EC-CV, which is introduced in Section~\ref{sec:eccv}.
\subsection{The frequency-severity framework} \label{sec:fs}
Consider a portfolio of $n$ policies over a fixed policy period, where each policy may have multiple claims. For each policy $i = 1, 2, \ldots,n$, let $\mathbf{x}_i\in\mathbb{R}^p$ denote the covariate vector, $K_i$ the number of claims, and $Y_{im}$ the amount of the $m$th claim, $m = 1, 2, \ldots,K_i$. The total claim amount for policy $i$ is $Y_i=\sum_{m=1}^{K_i}Y_{im}$, with $Y_i=0$ when $K_i=0$. In practice, the individual claim amounts $Y_{im}$ may not be recorded, and only the claim frequency $K_i$ and the total $Y_i$ are available in the data. The aggregate loss for this portfolio is given by
\begin{equation*}
S=\sum_{i=1}^n Y_i
=\sum_{i=1}^n\sum_{m=1}^{K_i}Y_{im}.
\end{equation*}

The frequency-severity model is commonly used to model the aggregate loss $S$. It has two components: the frequency component for the claim frequency $K_i$ and the severity component for the claim severity $Y_{im}$. A popular choice is the Poisson--gamma model, which assumes that $K_i$ follows a Poisson distribution with mean $\nu_i$, and $Y_{im}$ are independent and identically distributed according to a gamma distribution with a common shape parameter $\alpha>0$ and mean $\mu_i$, as in the gamma GLM. The claim severities are further assumed to be independent of the claim frequency $K_i$. To relate the two components to the covariates $\mathbf{x}_i$, we assume the log-link functions
\begin{equation*}
\log(\nu_i)=\mathbf{x}_i^\top\boldsymbol{\beta},
\qquad
\log(\mu_i)=\mathbf{x}_i^\top\boldsymbol{\gamma},
\end{equation*}
where $\boldsymbol{\beta}=(\beta_1,\ldots,\beta_p)^\top$ and $\boldsymbol{\gamma}=(\gamma_1,\ldots,\gamma_p)^\top$ are the regression coefficients for the frequency and severity components, respectively, and  a constant one is added into $\mathbf{x}_i$ for the intercepts. For simplicity, we assume that the two components use the same covariates, so that $\beta_j$ and $\gamma_j$ are the effects of covariate $j$ given the same set of the other covariates. Before fitting the model, we standardize the covariates, except the constant one, to have mean zero and unit variance, so that the magnitudes of their coefficients are comparable.

Under these assumptions, $Y_i$ follows a compound Poisson--gamma distribution, which has a point mass at zero. Conditional on $K_i=k\geq 1$, $Y_i$ follows a gamma distribution with shape parameter $k\alpha$ and mean $k\mu_i$. Its unconditional mean is $\nu_i\mu_i=\exp\{\mathbf{x}_i^\top(\boldsymbol{\beta}+\boldsymbol{\gamma})\}$, so the effect of covariate $j$ on the expected loss is determined by $\beta_j+\gamma_j$. See Chapter 9 of \citet{klugman2012loss} for a general introduction to aggregate loss models.

For each policy, we observe the claim frequency $k_i$ and the total claim amount $y_i$, which are realizations of $K_i$ and $Y_i$. With a fixed shape parameter $\alpha$, the negative log-likelihood is given by
\begin{equation*}
-\ell(\boldsymbol{\beta},\boldsymbol{\gamma})
=\sum_{i=1}^n\left\{\exp(\mathbf{x}_i^\top\boldsymbol{\beta})
-k_i\mathbf{x}_i^\top\boldsymbol{\beta}\right\}
+\alpha\sum_{i=1}^n\left\{k_i\mathbf{x}_i^\top\boldsymbol{\gamma}
+y_i\exp(-\mathbf{x}_i^\top\boldsymbol{\gamma})\right\}
+c,
\end{equation*}
where $c=\sum_{i=1}^n\log(k_i!)+\sum_{i:\,k_i\geq 1}\left\{\log\Gamma(k_i\alpha)-k_i\alpha\log\alpha-(k_i\alpha-1)\log y_i\right\}$ is a constant that does not depend on $\boldsymbol{\beta}$ or $\boldsymbol{\gamma}$. Note that $-\ell(\boldsymbol{\beta},\boldsymbol{\gamma})$ does not need the unrecorded individual claim amounts $y_{im}$ and it only uses the total claim amount $y_i$. The first sum in $-\ell(\boldsymbol{\beta},\boldsymbol{\gamma})$ is the negative log-likelihood of the Poisson GLM and the second sum comes from the gamma GLM. The two sums share no parameter, and $\boldsymbol{\beta}$ and $\boldsymbol{\gamma}$ are estimated separately. In practice, we estimate $\alpha$ by maximum likelihood under the frequency-severity model, and we treat it as fixed when we fit SAFE.

\subsection{Expected sign relationships and sign-aligned penalty}
\label{sec:objective}

As discussed in Section~\ref{sec:intro}, there is often documented knowledge about whether a covariate affects the claim frequency and the claim severity in the same direction or in opposite directions. To use this knowledge in estimation, we record it for covariate $j$ as its expected sign relationship, which only concerns the signs of $\beta_j$ and $\gamma_j$ and does not involve their magnitudes. If $\beta_j$ and $\gamma_j$ are expected to have the same sign, then we specify a same-sign relationship and set $u_j=1$. If they are expected to have opposite signs, then we specify an opposite-sign relationship and set $u_j=-1$. If neither is supported, then we specify no expected sign relationship and set $u_j=0$. For the intercept, we always set $u_j=0$. We call $\mathbf{u}=(u_1,\ldots,u_p)^\top$ the \textit{sign vector}. In applications, the sign vector should be specified before the model is fitted, and $u_j$ should be set to zero whenever an expected sign relationship is not supported by the underlying physical mechanism, the terms of the coverage, or earlier studies. Thus, $\mathbf{u}$ is a documented part of the model specification, like the choice of the covariates, the link function, and the distribution. The pair $(\beta_j,\gamma_j)$ is aligned if $u_j\beta_j\gamma_j\geq 0$, and it is misaligned if $u_j\beta_j\gamma_j<0$. In particular, the pair is aligned when $u_j=0$ or when one of the two coefficients is zero.

A straightforward way to use the expected sign relationships is to require every pair to be aligned, which leads to the problem
\begin{equation}
\min_{\boldsymbol{\beta},\boldsymbol{\gamma}\in\mathbb{R}^p}
-\ell(\boldsymbol{\beta},\boldsymbol{\gamma})
\quad\text{subject to}\quad
u_j\beta_j\gamma_j\geq 0,\ j=1,\ldots,p.
\label{eq:hard}
\end{equation}
For example, for a same-sign relationship, the coefficients $\beta_j$ and $\gamma_j$ in problem \eqref{eq:hard} cannot have different signs.

However, problem \eqref{eq:hard} can be too restrictive in practice. An expected sign relationship is often learned from other studies, and it may not hold for the data at hand. For example, \citet{berghuijs2016dominant} showed that the dominant flood-generating mechanisms differ across the regions of the United States, and an expected sign relationship that is valid in one region may fail in another. Thus, instead of enforcing the expected sign relationships, we use a penalty to \textit{encourage} the estimated coefficients to be aligned. Accordingly, we propose the program
\begin{equation}
\left(\widehat{\boldsymbol{\beta}},
\widehat{\boldsymbol{\gamma}}\right)
=
\underset{{\boldsymbol{\beta},\boldsymbol{\gamma}\in\mathbb{R}^p}}{\operatorname{argmin}}
\left\{
-\ell(\boldsymbol{\beta},\boldsymbol{\gamma})
+
\lambda\sum_{j=1}^p
\left(-u_j\beta_j\gamma_j\right)_+
\right\},
\label{eq:opt}
\end{equation}
where $\lambda\geq 0$ is a tuning parameter and $(a)_+=\max(a,0)$ denotes the positive part of $a$. We call the second term in \eqref{eq:opt} the \textit{sign-aligned penalty}, and we refer to the proposed method as SAFE. In our implementation, the negative log-likelihood in \eqref{eq:opt} is divided by $n$, so that the same values of $\lambda$ can be used for different sample sizes. A similar penalty has been used in multi-task learning \citep{bai2023sign}, where related tasks are encouraged to share the signs of their coefficients in order to improve prediction. In SAFE, the penalty links the two components of one loss model, and the relationship can be a same-sign or an opposite-sign one, which is specified for each covariate from documented knowledge.

\begin{figure}[!htbp]
\centering
\includegraphics[width=0.80\linewidth]{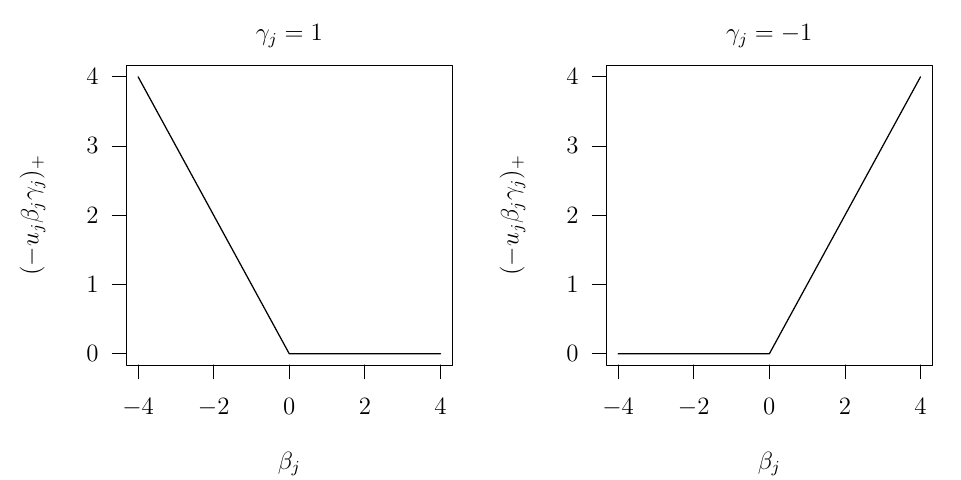}
\caption{The sign-aligned penalty $(-u_j\beta_j\gamma_j)_+$ as a function of $\beta_j$ with $u_j=1$. The left and right panels correspond to $\gamma_j=1$ and $\gamma_j=-1$, respectively. The penalty is zero when $\beta_j$ and $\gamma_j$ have the same sign and increases linearly when their signs differ.}
\label{fig:pen}
\end{figure}

Figure~\ref{fig:pen} plots the sign-aligned penalty $(-u_j\beta_j\gamma_j)_+$ with $u_j=1$ as a function of $\beta_j$, where $\gamma_j$ is fixed to be $1$ in the left panel and $-1$ in the right panel. In both panels, the penalty is zero when $\beta_j$ and $\gamma_j$ have the same sign, and it increases linearly when they have opposite signs. Thus, the penalty encourages $\beta_j$ and $\gamma_j$ to have the same sign, and it is heavier when the magnitudes of the two coefficients are larger. The same is true for $\gamma_j$ when $\beta_j$ is fixed. When $u_j=-1$, the two panels are switched, and the penalty encourages $\beta_j$ and $\gamma_j$ to have opposite signs. When $u_j=0$, the penalty is zero.

Aligned pairs are not penalized, so correct expected sign relationships do not distort the estimates in large samples. Specifically, if all the specified pairs are strictly aligned at the true coefficients, that is, $u_j\beta_j\gamma_j>0$ whenever $u_j\neq0$, and the frequency-severity estimates are consistent, then these estimates become aligned with probability tending to one and, by Lemma~\ref{lem:lambda-path}, SAFE does not change them. In contrast, ridge regression and the lasso \citep{tibshirani1996regression} still shrink the coefficients.

The tuning parameter $\lambda$ controls the strength of the sign-aligned penalty. When $\lambda=0$, the expected sign relationships are not used, and SAFE reduces to the frequency-severity model in Section~\ref{sec:fs}. A larger $\lambda$ gives more weight to the expected sign relationships, and the sum $\sum_{j=1}^p(-u_j\beta_j\gamma_j)_+$ at a solution of problem \eqref{eq:opt} does not increase with $\lambda$. When $\lambda$ goes to infinity, SAFE approaches problem \eqref{eq:hard}, in which the expected sign relationships are enforced. On the other hand, if all pairs in the estimates of the frequency-severity model are already aligned, then these estimates solve problem \eqref{eq:opt} for every $\lambda\geq 0$, so SAFE does not change a fit that agrees with the expected sign relationships. These properties hold for the global minimizers of problem \eqref{eq:opt}, and they are stated and proved in Appendix~\ref{app:lambda}. We next discuss how to select $\lambda$ in a data-driven way, so that the data determine how strictly the expected sign relationships are imposed.

\subsection{Electoral college cross-validation} \label{sec:eccv}
In SAFE, there are two challenges in selecting the tuning parameter $\lambda$ by CV. First, climate-related losses typically have many zeros and a few extremely large values. The CV error depends heavily on how the extremely large losses are distributed among the folds, and thus different random splits of the data may select very different values of $\lambda$. Second, the selected $\lambda$ tells us how strictly the expected sign relationships should be imposed, and thus it is important to identify the best value of $\lambda$. However, the candidate values of $\lambda$ can have close CV errors, which makes it hard to identify the best one. To address the two challenges, we adopt EC-CV \citep{zhan2022profile}. EC-CV can be understood as an advancement of the repeated $V$-fold CV, and thus we introduce the repeated CV first.

The repeated $V$-fold CV works as follows. Let $\Lambda$ be a set of candidate values of $\lambda$. For $s=1,\ldots,N$, we randomly split the $n$ policies into $V$ folds $\mathcal{F}_s^1,\ldots,\mathcal{F}_s^V$ of about the same size, and we compute the CV error of each $\lambda\in\Lambda$, denoted by $\mathrm{CV}_s(\lambda)$. The CV error is the mean of the squared prediction errors on the original scale, with $10\%$ trimmed from each tail. 
 The repeated CV selects the value of $\lambda$ with the smallest average CV error, that is,
\begin{equation}
\label{eq:repcv}
\widehat{\lambda}^{\mathrm{RCV}}=\underset{\lambda\in\Lambda}{\operatorname{argmin}}\ \frac{1}{N}\sum_{s=1}^{N}\mathrm{CV}_s(\lambda).
\end{equation}
When $N=1$, it reduces to the usual $V$-fold CV, which is known to be unstable under the random split \citep{rodriguez2009sensitivity,zhang2015cross,jiang2017error,wang2021honest}. A larger $N$ makes the selection more stable, which addresses the first challenge.

However, the repeated CV does not address the second challenge. When several values of $\lambda$ have close average CV errors, the average does not tell us whether the value with the smallest average is really the best one. EC-CV is designed to identify the best candidate. It uses the same CV errors $\mathrm{CV}_s(\lambda)$ as the repeated CV, and the only change is that the average in \eqref{eq:repcv} is replaced by a vote. Specifically, in the $s$th split, the value $\widehat{\lambda}_s=\operatorname{argmin}_{\lambda\in\Lambda}\mathrm{CV}_s(\lambda)$ receives one vote, and EC-CV selects the value of $\lambda$ with the most votes:
\begin{equation}
\label{eq:eccv}
\widehat{\lambda}^{\mathrm{EC\text{-}CV}}=\underset{\lambda\in\Lambda}{\operatorname{argmax}}\ \sum_{s=1}^{N}\mathbb{I}\{\widehat{\lambda}_s=\lambda\}.
\end{equation}
Thus, EC-CV counts how many times each value of $\lambda$ is the best. In addition, every split has exactly one vote, so a split with extremely large CV errors cannot dominate the selection. Following the convention in penalized regression, we choose the largest value of $\lambda$ when there is a tie.

\citet{zhan2022profile} showed that EC-CV outperforms both the usual $V$-fold CV and the repeated CV in selecting the best candidate, in particular when the responses have outliers. Throughout this paper, we use $V=5$ and $N=24$. In our simulations in Section~\ref{sec:simu}, EC-CV gives more accurate estimates than both the usual $V$-fold CV and the repeated CV.

\section{Algorithm} \label{sec:algorithm}
In this section, we develop an efficient algorithm to solve problem \eqref{eq:opt}. We first introduce the alternating minimization in Section~\ref{sec:altmin}, and then show how to solve each subproblem in Section~\ref{sec:beta}. The convergence of the algorithm is studied in Section~\ref{sec:conv}.
\subsection{Alternating minimization} \label{sec:altmin}
Although the objective function in problem \eqref{eq:opt} is not jointly convex in $(\boldsymbol{\beta},\boldsymbol{\gamma})$, we observe that it is convex in $\boldsymbol{\beta}$ when $\boldsymbol{\gamma}$ is fixed, and likewise it is convex in $\boldsymbol{\gamma}$ when $\boldsymbol{\beta}$ is fixed. Thus, we solve problem \eqref{eq:opt} by alternating minimization, in which we update one coefficient vector with the other fixed. Specifically, at the $t$th iteration, we update the two coefficient vectors as follows:
\begin{align}
\widehat{\boldsymbol{\beta}}^{[t+1]}&=\underset{\boldsymbol{\beta}\in\mathbb{R}^p}{\operatorname{argmin}}\left\{-\ell\left(\boldsymbol{\beta},\widehat{\boldsymbol{\gamma}}^{[t]}\right)+\lambda\sum_{j=1}^p\left(-u_j\beta_j\widehat{\gamma}_j^{[t]}\right)_+\right\},\label{eq:beta_sub}\\
\widehat{\boldsymbol{\gamma}}^{[t+1]}&=\underset{\boldsymbol{\gamma}\in\mathbb{R}^p}{\operatorname{argmin}}\left\{-\ell\left(\widehat{\boldsymbol{\beta}}^{[t+1]},\boldsymbol{\gamma}\right)+\lambda\sum_{j=1}^p\left(-u_j\widehat{\beta}_j^{[t+1]}\gamma_j\right)_+\right\}.\label{eq:gamma_sub}
\end{align}
Here, $\widehat{\boldsymbol{\beta}}^{[t]}$ and $\widehat{\boldsymbol{\gamma}}^{[t]}$ denote the estimates at the $t$th iteration. In Section~\ref{sec:beta}, we show how to solve problem \eqref{eq:beta_sub}, and problem \eqref{eq:gamma_sub} can be solved similarly.

\subsection{Solving the subproblems} \label{sec:beta}

For ease of notation, we write $\bar{\boldsymbol{\gamma}}=\widehat{\boldsymbol{\gamma}}^{[t]}$. Since the gamma part of the likelihood does not involve $\boldsymbol{\beta}$, problem \eqref{eq:beta_sub} becomes
\begin{equation}
\label{eq:beta_step}
\widehat{\boldsymbol{\beta}}^{[t+1]}=\underset{\boldsymbol{\beta}\in\mathbb{R}^p}{\operatorname{argmin}}\left\{\psi_1(\boldsymbol{\beta})+\psi_0(\boldsymbol{\beta})\right\},
\end{equation}
where
\begin{equation*}
\psi_1(\boldsymbol{\beta})=\sum_{i=1}^n\left\{\exp(\mathbf{x}_i^\top\boldsymbol{\beta})-k_i\mathbf{x}_i^\top\boldsymbol{\beta}\right\}
\quad\text{and}\quad
\psi_0(\boldsymbol{\beta})=\lambda\sum_{j=1}^p(-u_j\beta_j\bar{\gamma}_j)_+.
\end{equation*}
Note that $\psi_1$ is smooth and convex, and $\psi_0$ is convex but not differentiable. Thus, we solve problem \eqref{eq:beta_step} by the proximal gradient algorithm.

Let $\widehat{\boldsymbol{\beta}}_{[r]}$ denote the estimate at the $r$th iteration of the proximal gradient algorithm. Given a step size $d_r>0$, the next estimate is
\begin{equation}
\label{eq:beta_update}
\widehat{\boldsymbol{\beta}}_{[r+1]}=\underset{\boldsymbol{\beta}\in\mathbb{R}^p}{\operatorname{argmin}}\left\{\frac{1}{2d_r}\left\|\boldsymbol{\beta}-\mathbf{w}_{[r]}\right\|_2^2+\psi_0(\boldsymbol{\beta})\right\},
\end{equation}
where $\mathbf{w}_{[r]}=\widehat{\boldsymbol{\beta}}_{[r]}-d_r\nabla\psi_1(\widehat{\boldsymbol{\beta}}_{[r]})$. Since $\psi_0$ is a sum over the $p$ coordinates, problem \eqref{eq:beta_update} splits into $p$ one-dimensional problems. The following lemma gives the closed-form solution of each one-dimensional problem.

\begin{lemma}
\label{lem:soft-thresh}
Let $w,u,\gamma\in\mathbb{R}$ and $\eta\geq 0$. The optimization problem
\begin{equation}
\label{eq:lemma}
\min_{\beta\in\mathbb{R}}\left\{\frac{1}{2}(\beta-w)^2+\eta(-u\beta\gamma)_+\right\}
\end{equation}
has the unique minimizer
\begin{equation*}
\tilde{S}_{\eta,\gamma,u}(w)=\operatorname{sgn}(w)\left(|w|-\eta|u\gamma|\mathbb{I}\{wu\gamma<0\}\right)_+,
\end{equation*}
where $\operatorname{sgn}(0)=0$.
\end{lemma}

\begin{figure}[!htbp]
\centering
\includegraphics[width=0.70\linewidth]{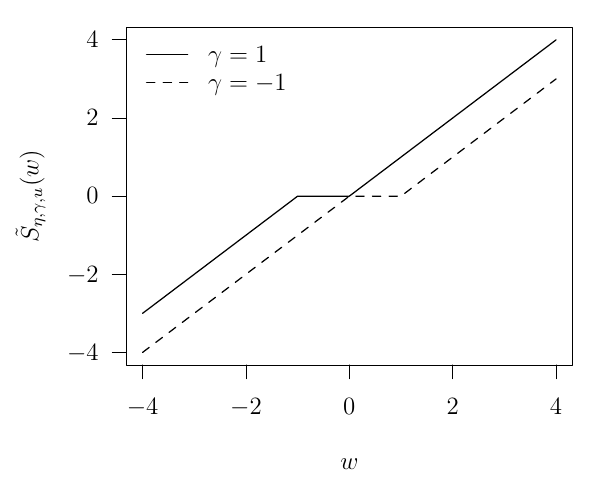}
\caption{Sign-aligned soft-thresholding operator with $\eta=1$ and $u=1$. The solid curve corresponds to $\gamma=1$, and the dashed curve corresponds to $\gamma=-1$.}
\label{fig:soft}
\end{figure}

We call $\tilde{S}_{\eta,\gamma,u}$ the \textit{sign-aligned soft-thresholding operator}. Figure~\ref{fig:soft} plots $\tilde{S}_{\eta,\gamma,u}(w)$ as a function of $w$ with $\eta=1$ and $u=1$, where $\gamma$ is $1$ for the solid curve and $-1$ for the dashed curve. When $w$ and $u\gamma$ have the same sign, the operator returns $w$ itself. When they have opposite signs, the operator shrinks $w$ toward zero by $\eta|u\gamma|$. In contrast, the usual soft-thresholding operator shrinks $w$ in both cases. By Lemma~\ref{lem:soft-thresh}, the solution of problem \eqref{eq:beta_update} is
\begin{equation}
\label{eq:beta_vector_update}
\widehat{\boldsymbol{\beta}}_{[r+1]}=\tilde{\mathbf{S}}_{d_r\lambda,\bar{\boldsymbol{\gamma}},\mathbf{u}}\left(\mathbf{w}_{[r]}\right),
\end{equation}
where $\tilde{\mathbf{S}}_{d_r\lambda,\bar{\boldsymbol{\gamma}},\mathbf{u}}$ applies $\tilde{S}_{d_r\lambda,\bar{\gamma}_j,u_j}$ to the $j$th coordinate. Thus, each iteration of the proximal gradient algorithm has a closed form.

To further speed up the algorithm, we use Nesterov's acceleration \citep{nesterov1983method,BT09}. Let $\bar{\boldsymbol{\beta}}_{[0]}=\widehat{\boldsymbol{\beta}}_{[0]}=\widehat{\boldsymbol{\beta}}^{[t]}$ and $c_0=1$. In the $r$th iteration, we replace $\widehat{\boldsymbol{\beta}}_{[r]}$ in \eqref{eq:beta_vector_update} by $\bar{\boldsymbol{\beta}}_{[r]}$ and compute
\begin{equation}
\label{eq:safe-accelerated-update}
\widehat{\boldsymbol{\beta}}_{[r+1]}=\tilde{\mathbf{S}}_{d_r\lambda,\bar{\boldsymbol{\gamma}},\mathbf{u}}\left(\bar{\boldsymbol{\beta}}_{[r]}-d_r\nabla\psi_1(\bar{\boldsymbol{\beta}}_{[r]})\right).
\end{equation}
We then update
\begin{equation}
\label{eq:safe-nesterov-extrapolation}
\bar{\boldsymbol{\beta}}_{[r+1]}=\widehat{\boldsymbol{\beta}}_{[r+1]}+\frac{c_r-1}{c_{r+1}}\left(\widehat{\boldsymbol{\beta}}_{[r+1]}-\widehat{\boldsymbol{\beta}}_{[r]}\right),
\end{equation}
where $c_{r+1}=\left(1+\sqrt{1+4c_r^2}\right)/2$.

We select the step size $d_r$ by a backtracking line search, which starts from the Barzilai--Borwein step size \citep{barzilai1988two}. Specifically, let $\mathbf{s}_r=\bar{\boldsymbol{\beta}}_{[r]}-\bar{\boldsymbol{\beta}}_{[r-1]}$ and $\mathbf{y}_r=\nabla\psi_1(\bar{\boldsymbol{\beta}}_{[r]})-\nabla\psi_1(\bar{\boldsymbol{\beta}}_{[r-1]})$. We compute
\begin{equation}
\label{eq:stepsize}
a_r=\max\left\{\frac{\mathbf{s}_r^\top\mathbf{s}_r}{\mathbf{s}_r^\top\mathbf{y}_r},a\right\},
\end{equation}
where $a>0$ is a lower bound, and we set $a_r=a$ if $r=0$ or $\mathbf{s}_r^\top\mathbf{y}_r\leq 0$. We then set $d_r=a_rb^{l}$, where $b\in(0,1)$ and $l$ is the smallest nonnegative integer such that
\begin{equation}
\label{eq:line_search}
\psi_1(\widehat{\boldsymbol{\beta}}_{[r+1]})\leq\psi_1(\bar{\boldsymbol{\beta}}_{[r]})+(\widehat{\boldsymbol{\beta}}_{[r+1]}-\bar{\boldsymbol{\beta}}_{[r]})^\top\nabla\psi_1(\bar{\boldsymbol{\beta}}_{[r]})+\frac{1}{2d_r}\left\|\widehat{\boldsymbol{\beta}}_{[r+1]}-\bar{\boldsymbol{\beta}}_{[r]}\right\|_2^2,
\end{equation}
where $\widehat{\boldsymbol{\beta}}_{[r+1]}$ is computed from \eqref{eq:safe-accelerated-update} with the step size $d_r$. In our implementation, we use $b=1/2$ and $a=1/\|\nabla\psi_1(\bar{\boldsymbol{\beta}}_{[r]})\|_2$.

We repeat the above iteration until convergence. Then, among the inner iterates generated before stopping, including the starting point $\widehat{\boldsymbol{\beta}}_{[0]}=\widehat{\boldsymbol{\beta}}^{[t]}$, we take the one with the smallest value of $\psi_1+\psi_0$ as $\widehat{\boldsymbol{\beta}}^{[t+1]}$. Thus, this update never increases the objective function in \eqref{eq:opt}. Problem \eqref{eq:gamma_sub} is solved in the same way, with $\psi_1$ replaced by the gamma part of the negative log-likelihood. The whole algorithm is summarized in Algorithm~\ref{alg:alt_min}. We start from the estimates of the frequency-severity model. When problem \eqref{eq:opt} is solved for a sequence of $\lambda$ values, we solve it from the largest value to the smallest, and we use the solution at the previous value as the initial value, which is known as the warm start.

\begin{algorithm}
\caption{The SAFE algorithm for solving problem \eqref{eq:opt}}
\label{alg:alt_min}
\begin{algorithmic}[1]
\REQUIRE Data $\{(\mathbf{x}_i,k_i,y_i)\}_{i=1}^n$, sign vector $\mathbf{u}$, tuning parameter $\lambda$, and shape parameter $\alpha$.
\STATE Initialize $\widehat{\boldsymbol{\beta}}^{[0]}$ and $\widehat{\boldsymbol{\gamma}}^{[0]}$ by the estimates of the frequency-severity model.
\FOR{$t=0,1,2,\ldots$ until convergence}
    \STATE Set $\bar{\boldsymbol{\gamma}}=\widehat{\boldsymbol{\gamma}}^{[t]}$, $\bar{\boldsymbol{\beta}}_{[0]}=\widehat{\boldsymbol{\beta}}_{[0]}=\widehat{\boldsymbol{\beta}}^{[t]}$, and $c_0=1$.
    \FOR{$r=0,1,2,\ldots$ until convergence}
        \STATE Compute $a_r$ by \eqref{eq:stepsize}.
        \STATE Find the smallest nonnegative integer $l$ such that $d_r=a_rb^l$ and $\widehat{\boldsymbol{\beta}}_{[r+1]}$ in \eqref{eq:safe-accelerated-update} satisfy \eqref{eq:line_search}.
        \STATE Compute $c_{r+1}=\left(1+\sqrt{1+4c_r^2}\right)/2$ and $\bar{\boldsymbol{\beta}}_{[r+1]}$ by \eqref{eq:safe-nesterov-extrapolation}.
    \ENDFOR
    \STATE Set $\widehat{\boldsymbol{\beta}}^{[t+1]}$ to be the inner iterate with the smallest value of $\psi_1+\psi_0$, including $\widehat{\boldsymbol{\beta}}_{[0]}$.
    \STATE Compute $\widehat{\boldsymbol{\gamma}}^{[t+1]}$ in the same way, with $\widehat{\boldsymbol{\beta}}^{[t+1]}$ fixed.
\ENDFOR
\ENSURE $\widehat{\boldsymbol{\beta}}^{[t+1]}$ and $\widehat{\boldsymbol{\gamma}}^{[t+1]}$.
\end{algorithmic}
\end{algorithm}

\subsection{Convergence} \label{sec:conv}

To study the convergence of the proposed algorithm, write
the SAFE objective function as
\begin{equation}
\label{eq:safe-inexact-objective}
F(\boldsymbol{\beta},\boldsymbol{\gamma})
=
f_\beta(\boldsymbol{\beta})
+
f_\gamma(\boldsymbol{\gamma})
+
P(\boldsymbol{\beta},\boldsymbol{\gamma}),
\end{equation}
where
\begin{align*}
f_\beta(\boldsymbol{\beta})
&=
\sum_{i=1}^n
\left\{
\exp(\mathbf{x}_i^\top\boldsymbol{\beta})
-k_i\mathbf{x}_i^\top\boldsymbol{\beta}
\right\},\\
f_\gamma(\boldsymbol{\gamma})
&=
\sum_{i=1}^n
\left\{
\alpha k_i\mathbf{x}_i^\top\boldsymbol{\gamma}
+\alpha y_i\exp(-\mathbf{x}_i^\top\boldsymbol{\gamma})
\right\},\\
P(\boldsymbol{\beta},\boldsymbol{\gamma})
&=
\lambda\sum_{j=1}^p
(-u_j\beta_j\gamma_j)_+.
\end{align*}
For notational convenience, let
$\boldsymbol{\beta}^t=\widehat{\boldsymbol{\beta}}^{[t]}$,
$\boldsymbol{\gamma}^t=\widehat{\boldsymbol{\gamma}}^{[t]}$,
and $z^t=(\boldsymbol{\beta}^t,\boldsymbol{\gamma}^t)$.
For any $z=(\boldsymbol{\beta},\boldsymbol{\gamma})$,
define the block optimality gaps
\begin{align}
\mathcal D_\beta(z)
&=
F(\boldsymbol{\beta},\boldsymbol{\gamma})
-
\inf_{\mathbf b\in\mathbb R^p}
F(\mathbf b,\boldsymbol{\gamma}),
\nonumber\\
\mathcal D_\gamma(z)
&=
F(\boldsymbol{\beta},\boldsymbol{\gamma})
-
\inf_{\mathbf g\in\mathbb R^p}
F(\boldsymbol{\beta},\mathbf g),
\nonumber\\
\mathcal D(z)
&=
\mathcal D_\beta(z)+\mathcal D_\gamma(z).
\label{eq:safe-block-gap}
\end{align}
Note that $\mathcal{D}(z)=0$ if and only if the objective value cannot be reduced by changing $\boldsymbol{\beta}$ alone or $\boldsymbol{\gamma}$ alone.

Since $F$ is not convex and not differentiable, we use the Clarke subdifferential \citep{clarke1990optimization} to describe its stationary points. The Clarke subdifferential of $F$ at $z$ is defined as
\begin{equation*}
\partial_C F(z)=\operatorname{conv}\left\{\lim_{k\to\infty}\nabla F(z_k):\ z_k\to z\ \text{and}\ F\ \text{is differentiable at}\ z_k\right\},
\end{equation*}
where $\operatorname{conv}$ denotes the convex hull. We say that $z$ is a Clarke stationary point of $F$ if $\mathbf{0}\in\partial_C F(z)$. Every local minimizer of $F$ is a Clarke stationary point. When $F$ is differentiable at $z$, the condition reduces to $\nabla F(z)=\mathbf{0}$.

In practice, each subproblem is solved up to a small tolerance. In addition, by the choice of $\widehat{\boldsymbol{\beta}}^{[t+1]}$ and $\widehat{\boldsymbol{\gamma}}^{[t+1]}$ in Section~\ref{sec:beta}, each block update in Algorithm~\ref{alg:alt_min} does not increase the objective value. The following theorem establishes the convergence of the objective value and the stationarity of the accumulation points when the subproblems are not solved exactly.

\begin{theorem}
\label{thm:safe-inexact-alternating}
Suppose that the initial level set
\[
\mathcal M_0
=
\left\{
z\in\mathbb R^{2p}:F(z)\leq F(z^0)
\right\}
\]
is compact. Let $\{\varepsilon_{1,t}\}_{t\geq 0}$ and
$\{\varepsilon_{2,t}\}_{t\geq 0}$ be nonnegative sequences
such that, at each outer iteration, the
block updates satisfy
\begin{align}
F(\boldsymbol{\beta}^{t+1},\boldsymbol{\gamma}^t)
&\leq
\inf_{\mathbf b\in\mathbb R^p}
F(\mathbf b,\boldsymbol{\gamma}^t)+\varepsilon_{1,t},
\nonumber\\
F(\boldsymbol{\beta}^{t+1},\boldsymbol{\gamma}^{t+1})
&\leq
\inf_{\mathbf g\in\mathbb R^p}
F(\boldsymbol{\beta}^{t+1},\mathbf g)+\varepsilon_{2,t}.
\label{eq:safe-inexact-block-updates}
\end{align}
Further assume that the updates satisfy
the blockwise descent condition
\begin{equation}
F(z^{t+1})
\leq
F(\boldsymbol{\beta}^{t+1},\boldsymbol{\gamma}^t)
\leq
F(z^t).
\label{eq:safe-blockwise-descent}
\end{equation}
Then the following results hold.

\begin{enumerate}
\item[(i)]
All outer iterates and intermediate block iterates
remain in $\mathcal M_0$.
Moreover, the sequence $\{F(z^t)\}_{t\geq 0}$
is monotonically nonincreasing and converges
to a finite limit.

\item[(ii)]
Let
$F_*=\min_{z\in\mathbb R^{2p}}F(z)$,
$\Delta_0=F(z^0)-F_*$, and
$\varepsilon_t=\varepsilon_{1,t}+\varepsilon_{2,t}$.
For every integer $T\geq 1$,
\begin{equation}
\min_{0\leq t<T}\mathcal D(z^t)
\leq
\frac{
2\Delta_0+
\sum_{t=0}^{T-1}\varepsilon_t
}{T}.
\label{eq:safe-inexact-gap-rate}
\end{equation}

\item[(iii)]
If $\varepsilon_t\to 0$, then
$\mathcal D(z^t)\to 0$.
Furthermore, every accumulation point
$z^\star=
(\boldsymbol{\beta}^\star,
\boldsymbol{\gamma}^\star)$
is a coordinatewise minimizer and a Clarke stationary point of $F$.
\end{enumerate}
\end{theorem}

Theorem~\ref{thm:safe-inexact-alternating} has three implications. First, the objective value of SAFE converges to a finite limit. Second, when the subproblems are solved accurately enough so that $\sum_{t=0}^{\infty}\varepsilon_t<\infty$, the bound in \eqref{eq:safe-inexact-gap-rate} shows that the smallest block optimality gap among the first $T$ iterations goes to zero at the rate $O(1/T)$. Third, when $\varepsilon_t\to 0$, the objective value at every accumulation point cannot be reduced by changing $\boldsymbol{\beta}$ alone or $\boldsymbol{\gamma}$ alone.

The proofs of Lemma~\ref{lem:soft-thresh} and Theorem~\ref{thm:safe-inexact-alternating} are given in Appendix~\ref{app:proofs}. The appendix also gives a rate for the proximal gradient mapping, which is another common measure of stationarity. For a fixed and small enough step size, the smallest norm of this mapping among the first $T$ iterations goes to zero at the rate $O(T^{-1/2})$ when $\sum_{t=0}^{\infty}\varepsilon_t<\infty$, as shown in Corollary~\ref{cor:safe-inexact-pg-rate}.

\section{Simulation} \label{sec:simu}

In this section, we conduct simulation studies with three objectives. First, we examine the performance of SAFE under correct, incomplete, and partly wrong sign vectors. Second, we compare EC-CV with the usual $V$-fold CV and the repeated CV. Third, we examine how the run time of the algorithm grows with the sample size.

\subsection{Performance under different sign vectors} \label{sec:simu-relations}
We generate the covariates $\mathbf{x}_i$ from the multivariate normal distribution $N_p(\mathbf{0},\boldsymbol{\Sigma})$ with $p=5$ and $\Sigma_{jl}=0.5+0.5\,\mathbb{I}\{j=l\}$. The true coefficients are
\begin{equation*}
\boldsymbol{\beta}=(0.15,\,0.5,\,0.2,\,0.35,\,0.5)^\top
\quad\text{and}\quad
\boldsymbol{\gamma}=(0.3,\,0.1,\,0.2,\,-0.5,\,-0.35)^\top.
\end{equation*}
Thus, $\beta_j$ and $\gamma_j$ have the same sign for the first three covariates and opposite signs for the last two. For each policy, the claim frequency $k_i$ and the total claim amount $y_i$ are generated from the Poisson--gamma model in Section~\ref{sec:fs} with $\alpha=1$ and
\begin{equation*}
\nu_i=\exp\left(\mathbf{x}_i^\top\boldsymbol{\beta}+e_{1i}\right)
\quad\text{and}\quad
\mu_i=\exp\left(\mathbf{x}_i^\top\boldsymbol{\gamma}+e_{2i}\right),
\end{equation*}
where $e_{1i}\sim N(0,s^2)$ and $e_{2i}\sim N(0,0.75^2)$ are independent. We consider $s=2.0$, $2.5$, and $3.0$. The terms $e_{1i}$ and $e_{2i}$ represent heterogeneity that is not explained by the covariates. The conditional means $\mathbb{E}(\nu_i\mid\mathbf{x}_i)=\exp(\mathbf{x}_i^\top\boldsymbol{\beta}+s^2/2)$ and $\mathbb{E}(\mu_i\mid\mathbf{x}_i)=\exp(\mathbf{x}_i^\top\boldsymbol{\gamma}+0.75^2/2)$ are still log-linear with the same coefficients of the covariates, but the data do not follow the Poisson--gamma model given $\mathbf{x}_i$ alone. Thus, the simulation examines SAFE when its distributional assumptions do not hold. The training set has $n=100$ or $400$ policies, and an independent test set has $2000$ policies.

We compare four sign vectors. The correct sign vector is $\mathbf{u}=(1,1,1,-1,-1)^\top$, which agrees with the true coefficients for all five covariates. The incomplete sign vector is $\mathbf{u}=(1,1,0,-1,0)^\top$, which is correct for three covariates and leaves the other two unspecified. The partly wrong sign vector is $\mathbf{u}=(1,1,-1,-1,0)^\top$, which is correct for three covariates, wrong for the third covariate, and unspecified for the last one. With no expected sign relationship, we have $\mathbf{u}=\mathbf{0}$, and SAFE reduces to the frequency-severity model in Section~\ref{sec:fs}. For the first three vectors, $\lambda$ is selected from the 22 candidate values $10^{2},10^{1.5},\ldots,10^{-8}$, and $10^{-12}$ by EC-CV with $V=5$ and $N=24$, and the model is then refitted on the whole training set. The smallest value is effectively zero, so the candidates include the frequency-severity fit. We fix $\alpha=1$ in all fits.

We report two estimation errors and two prediction errors. The estimation errors of $\boldsymbol{\beta}$ and $\boldsymbol{\gamma}$ are measured by the root mean squared error (RMSE), defined as
\begin{equation*}
\operatorname{RMSE}(\boldsymbol{\beta})=\left\{\frac{1}{p}\left\|\widehat{\boldsymbol{\beta}}-\boldsymbol{\beta}\right\|_2^2\right\}^{1/2}
\quad\text{and}\quad
\operatorname{RMSE}(\boldsymbol{\gamma})=\left\{\frac{1}{p}\left\|\widehat{\boldsymbol{\gamma}}-\boldsymbol{\gamma}\right\|_2^2\right\}^{1/2},
\end{equation*}
which are presented in Tables~\ref{tab:simu_p5n1_b} and \ref{tab:simu_p5n1_g}. The first prediction error is that of the claim amounts on the test set on the $\log(1+y)$ scale,
\begin{equation*}
\operatorname{RMSE}(\log(1+\mathbf{y}))=\left\{\frac{1}{n_{\mathrm{test}}}\left\|\log(1+\widehat{\mathbf{y}})-\log(1+\mathbf{y})\right\|_2^2\right\}^{1/2},
\end{equation*}
where $\mathbf{y}$ contains the observed total claim amounts of the test policies, and $\widehat{\mathbf{y}}$ contains their predicted values $\widehat{y}_i=\exp(\mathbf{x}_i^\top\widehat{\boldsymbol{\beta}})\exp(\mathbf{x}_i^\top\widehat{\boldsymbol{\gamma}})$. The second one concerns the extreme loss of the portfolio. Let $S=\sum_{i=1}^{n_{\mathrm{train}}}Y_i$ be the aggregate loss of a new period for the $n_{\mathrm{train}}$ policies in the training set, with their covariates held fixed. For $\tau\in(0,1)$, the value-at-risk is $\operatorname{VaR}_{\tau}(S)=\inf\{t:\Pr(S\leq t)\geq\tau\}$, and the expected shortfall is $\operatorname{ES}_{\tau}(S)=\mathbb{E}\{S\mid S\geq\operatorname{VaR}_{\tau}(S)\}$. We compute $\operatorname{ES}_{\tau}(S)$ by Monte Carlo simulation from the Poisson--gamma model with the means $\mathbb{E}(\nu_i\mid\mathbf{x}_i)$ and $\mathbb{E}(\mu_i\mid\mathbf{x}_i)$, and we compute $\widehat{\operatorname{ES}}_{\tau}(S)$ in the same way with the fitted model. Thus, the target is the expected shortfall of the Poisson--gamma model with the correct means, which does not include the extra variation from $e_{1i}$ and $e_{2i}$. Denote by $\operatorname{RMSE}(\log\operatorname{ES})$ the  RMSE of $\log\{\widehat{\operatorname{ES}}_{\tau}(S)\}$ against $\log\{\operatorname{ES}_{\tau}(S)\}$ over the replications, with $\tau=0.975$. The two prediction errors are presented in Tables~\ref{tab:simu_p5n1_y} and \ref{tab:simu_p5n1_esy}. All results are based on 500 independent replications. In each replication, SAFE and the frequency-severity model are fitted to the same data set. Thus, we use a one-sided paired $t$-test to check whether the error of SAFE is significantly smaller than that of the frequency-severity model. The $p$-values are reported in Tables~\ref{tab:simu_p5n1_b}--\ref{tab:simu_p5n1_y}.

\begin{table}[!htbp]
\centering\singlespacing\renewcommand{\arraystretch}{1.08}
\caption{$\operatorname{RMSE}(\boldsymbol{\beta})$ of SAFE under the three nonzero sign vectors and of the frequency-severity model, which has $\mathbf{u}=\mathbf{0}$.}
\label{tab:simu_p5n1_b}
\begin{tabular}{llcccc}
\toprule
& & Correct & Incomplete
& \makecell{Partly\\ wrong}
& $\mathbf{u}=\mathbf{0}$ \\
\midrule
$n_{\mathrm{train}}=100$
& $s=2.0$
& 0.496$_{(0.015)}$
& 0.519$_{(0.015)}$
& 0.508$_{(0.015)}$
& 0.548$_{(0.015)}$ \\
& $p$-value
& $<0.001$ & $<0.001$ & $<0.001$ & \\
& $s=2.5$
& 0.658$_{(0.027)}$
& 0.686$_{(0.027)}$
& 0.669$_{(0.027)}$
& 0.721$_{(0.027)}$ \\
& $p$-value
& $<0.001$ & $<0.001$ & $<0.001$ & \\
& $s=3.0$
& 0.867$_{(0.052)}$
& 0.884$_{(0.052)}$
& 0.873$_{(0.052)}$
& 0.914$_{(0.052)}$ \\
& $p$-value
& $<0.001$ & $<0.001$ & $<0.001$ & \\
\midrule
$n_{\mathrm{train}}=400$
& $s=2.0$
& 0.340$_{(0.009)}$
& 0.346$_{(0.009)}$
& 0.342$_{(0.009)}$
& 0.364$_{(0.009)}$ \\
& $p$-value
& $<0.001$ & $<0.001$ & $<0.001$ & \\
& $s=2.5$
& 0.460$_{(0.013)}$
& 0.471$_{(0.013)}$
& 0.465$_{(0.013)}$
& 0.493$_{(0.013)}$ \\
& $p$-value
& $<0.001$ & $<0.001$ & $<0.001$ & \\
& $s=3.0$
& 0.600$_{(0.018)}$
& 0.609$_{(0.018)}$
& 0.606$_{(0.018)}$
& 0.624$_{(0.018)}$ \\
& $p$-value
& $<0.001$ & $<0.001$ & $<0.001$ & \\
\bottomrule
\end{tabular}
\par\medskip
\begin{minipage}{\linewidth}
\raggedright \textit{Note.} Each entry is the average over 500 replications, with the standard error in parentheses. The $p$-values are from one-sided paired $t$-tests of whether the error of the frequency-severity model is larger. RMSE denotes root mean squared error. The training sample size is $n_{\rm train}$, and $s$ is the standard deviation of the noise in the log-frequency model.
\end{minipage}
\end{table}

\begin{table}[!htbp]
\centering\singlespacing\renewcommand{\arraystretch}{1.08}
\caption{$\operatorname{RMSE}(\boldsymbol{\gamma})$ of SAFE under the three nonzero sign vectors and of the frequency-severity model, which has $\mathbf{u}=\mathbf{0}$.}
\label{tab:simu_p5n1_g}
\begin{tabular}{llcccc}
\toprule
& & Correct & Incomplete
& \makecell{Partly\\ wrong}
& $\mathbf{u}=\mathbf{0}$ \\
\midrule
$n_{\mathrm{train}}=100$
& $s=2.0$
& 0.255$_{(0.005)}$
& 0.259$_{(0.005)}$
& 0.260$_{(0.005)}$
& 0.271$_{(0.005)}$ \\
& $p$-value
& $<0.001$ & $<0.001$ & $<0.001$ & \\
& $s=2.5$
& 0.283$_{(0.006)}$
& 0.290$_{(0.006)}$
& 0.290$_{(0.006)}$
& 0.302$_{(0.006)}$ \\
& $p$-value
& $<0.001$ & $<0.001$ & $<0.001$ & \\
& $s=3.0$
& 0.312$_{(0.006)}$
& 0.317$_{(0.007)}$
& 0.316$_{(0.006)}$
& 0.331$_{(0.007)}$ \\
& $p$-value
& $<0.001$ & $<0.001$ & $<0.001$ & \\
\midrule
$n_{\mathrm{train}}=400$
& $s=2.0$
& 0.174$_{(0.003)}$
& 0.176$_{(0.003)}$
& 0.177$_{(0.003)}$
& 0.183$_{(0.004)}$ \\
& $p$-value
& $<0.001$ & $<0.001$ & $<0.001$ & \\
& $s=2.5$
& 0.207$_{(0.004)}$
& 0.211$_{(0.004)}$
& 0.212$_{(0.004)}$
& 0.217$_{(0.004)}$ \\
& $p$-value
& $<0.001$ & $<0.001$ & $<0.001$ & \\
& $s=3.0$
& 0.241$_{(0.005)}$
& 0.247$_{(0.005)}$
& 0.246$_{(0.005)}$
& 0.252$_{(0.005)}$ \\
& $p$-value
& $<0.001$ & $<0.001$ & $<0.001$ & \\
\bottomrule
\end{tabular}
\par\medskip
\begin{minipage}{\linewidth}
\raggedright \textit{Note.} Each entry is the average over 500 replications, with the standard error in parentheses. The $p$-values are from one-sided paired $t$-tests of whether the error of the frequency-severity model is larger. RMSE denotes root mean squared error. The training sample size is $n_{\rm train}$, and $s$ is the standard deviation of the noise in the log-frequency model.
\end{minipage}
\end{table}

Tables~\ref{tab:simu_p5n1_b} and \ref{tab:simu_p5n1_g} display the estimation errors. With each of the three nonzero sign vectors, SAFE has smaller errors than the frequency-severity model for both $\boldsymbol{\beta}$ and $\boldsymbol{\gamma}$ in all six settings, and all the differences are significant at the $5\%$ level. The correct sign vector gives the smallest errors. It reduces the error of $\boldsymbol{\beta}$ by about $4\%$ to $9\%$ and the error of $\boldsymbol{\gamma}$ by about $4\%$ to $6\%$ over the six settings. For example, when $n_{\mathrm{train}}=100$ and $s=2.0$, it reduces the error of $\boldsymbol{\beta}$ from $0.548$ to $0.496$ and the error of $\boldsymbol{\gamma}$ from $0.271$ to $0.255$. The incomplete and the partly wrong sign vectors also reduce both errors in all the settings. For $\boldsymbol{\beta}$, the partly wrong sign vector even has smaller errors than the incomplete one. A possible reason is that the penalty from the wrong relationship also shrinks the estimates and reduces their variance.

Table~\ref{tab:simu_p5n1_y} presents the prediction errors on the test set. With each of the three nonzero sign vectors, SAFE predicts the claim amounts more accurately than the frequency-severity model in all the settings, and the differences are again significant at the $5\%$ level. However, the reductions are below $1\%$, so the main benefit of the expected sign relationships is in the coefficient estimates. Table~\ref{tab:simu_p5n1_esy} shows the errors for the expected shortfall, where the results are mixed. SAFE has smaller errors than the frequency-severity model when $s=2.0$ and when $n_{\mathrm{train}}=400$ and $s=2.5$. The errors are about the same when $n_{\mathrm{train}}=100$ and $s=2.5$, and those of SAFE are slightly larger for all three nonzero sign vectors when $s=3.0$. Thus, better coefficient estimates do not always lead to a better estimate of the expected shortfall, which also depends on the overall level of the losses. This is more evident when the unexplained heterogeneity is large.

\begin{table}[!htbp]
\centering\singlespacing\renewcommand{\arraystretch}{1.08}
\caption{$\operatorname{RMSE}(\log(1+\mathbf{y}))$ on the test set of 2000 policies, for SAFE under the three nonzero sign vectors and for the frequency-severity model, which has $\mathbf{u}=\mathbf{0}$.}
\label{tab:simu_p5n1_y}
\begin{tabular}{llcccc}
\toprule
& & Correct & Incomplete
& \makecell{Partly\\ wrong}
& $\mathbf{u}=\mathbf{0}$ \\
\midrule
$n_{\mathrm{train}}=100$
& $s=2.0$
& 1.873$_{(0.013)}$
& 1.877$_{(0.013)}$
& 1.876$_{(0.014)}$
& 1.883$_{(0.014)}$ \\
& $p$-value
& $<0.001$ & $<0.001$ & $<0.001$ & \\
& $s=2.5$
& 2.445$_{(0.020)}$
& 2.450$_{(0.020)}$
& 2.451$_{(0.020)}$
& 2.457$_{(0.020)}$ \\
& $p$-value
& $<0.001$ & 0.002 & 0.022 & \\
& $s=3.0$
& 3.082$_{(0.028)}$
& 3.089$_{(0.028)}$
& 3.089$_{(0.028)}$
& 3.101$_{(0.028)}$ \\
& $p$-value
& $<0.001$ & $<0.001$ & $<0.001$ & \\
\midrule
$n_{\mathrm{train}}=400$
& $s=2.0$
& 1.894$_{(0.010)}$
& 1.896$_{(0.010)}$
& 1.896$_{(0.010)}$
& 1.902$_{(0.010)}$ \\
& $p$-value
& $<0.001$ & $<0.001$ & $<0.001$ & \\
& $s=2.5$
& 2.556$_{(0.016)}$
& 2.559$_{(0.016)}$
& 2.562$_{(0.016)}$
& 2.567$_{(0.016)}$ \\
& $p$-value
& $<0.001$ & $<0.001$ & $<0.001$ & \\
& $s=3.0$
& 3.330$_{(0.024)}$
& 3.336$_{(0.024)}$
& 3.338$_{(0.024)}$
& 3.350$_{(0.024)}$ \\
& $p$-value
& $<0.001$ & $<0.001$ & $<0.001$ & \\
\bottomrule
\end{tabular}
\par\medskip
\begin{minipage}{\linewidth}
\raggedright \textit{Note.} Each entry is the average over 500 replications, with the standard error in parentheses. The $p$-values are from one-sided paired $t$-tests of whether the error of the frequency-severity model is larger. RMSE denotes root mean squared error. The training sample size is $n_{\rm train}$, and $s$ is the standard deviation of the noise in the log-frequency model.
\end{minipage}
\end{table}

\begin{table}[!htbp]
\centering\singlespacing\renewcommand{\arraystretch}{1.08}
\caption{$\operatorname{RMSE}(\log\operatorname{ES})$ with $\tau=0.975$ over 500 replications, for SAFE under the three nonzero sign vectors and for the frequency-severity model, which has $\mathbf{u}=\mathbf{0}$.}
\label{tab:simu_p5n1_esy}
\begin{tabular}{llcccc}
\toprule
& & Correct & Incomplete
& \makecell{Partly\\ wrong}
& $\mathbf{u}=\mathbf{0}$ \\
\midrule
$n_{\mathrm{train}}=100$
& $s=2.0$
& 0.674
& 0.673
& 0.673
& 0.680 \\
& $s=2.5$
& 0.964
& 0.961
& 0.961
& 0.962 \\
& $s=3.0$
& 1.367
& 1.358
& 1.363
& 1.351 \\
\midrule
$n_{\mathrm{train}}=400$
& $s=2.0$
& 0.454
& 0.456
& 0.456
& 0.464 \\
& $s=2.5$
& 0.674
& 0.675
& 0.678
& 0.683 \\
& $s=3.0$
& 0.986
& 0.983
& 0.990
& 0.982 \\
\bottomrule
\end{tabular}
\par\medskip
\begin{minipage}{\linewidth}
\raggedright \textit{Note.} RMSE denotes root mean squared error. The training sample size is $n_{\rm train}$, and $s$ is the standard deviation of the noise in the log-frequency model. ES denotes expected shortfall.
\end{minipage}
\end{table}

In addition, the expected sign relationships help more when the sample is small. With the correct sign vector and $s=2.0$, the error of $\boldsymbol{\beta}$ decreases from $0.548$ to $0.496$ when $n_{\mathrm{train}}=100$, and from $0.364$ to $0.340$ when $n_{\mathrm{train}}=400$. Thus, the expected sign relationships are most useful when the data alone are not enough to estimate the coefficients accurately.

\subsection{Benefit of EC-CV}

We next compare three ways to select $\lambda$ in SAFE. The usual $V$-fold CV uses one random split, and the repeated CV and EC-CV use the same $N=24$ random splits. The repeated CV averages the CV errors over the splits, and EC-CV takes a vote. The goal of EC-CV is to identify the best candidate, so we compare the three ways by the estimation error of $\boldsymbol{\beta}$, which is presented in Table~\ref{tab:cv_mse}. EC-CV has the smallest error in all 18 comparisons. We further conduct one-sided paired $t$-tests to compare EC-CV with the repeated CV. At the $5\%$ level, EC-CV is significantly better in 17 of the 18 comparisons. Thus, it is beneficial to use EC-CV to select $\lambda$.

\begin{table}[!htbp]
\centering\singlespacing\renewcommand{\arraystretch}{1.08}
\caption{$\operatorname{RMSE}(\boldsymbol{\beta})$ of SAFE when $\lambda$ is selected by the usual $V$-fold CV (one split), by the repeated CV, and by EC-CV, where the last two use the same $N=24$ splits.}
\label{tab:cv_mse}
\begin{tabular}{lllccc}
\toprule
& & & Correct & Incomplete & \makecell{Partly\\ wrong} \\
\midrule
$n_{\mathrm{train}}=100$ & $s=2.0$ & Usual CV & 0.514$_{(0.015)}$ & 0.526$_{(0.015)}$ & 0.518$_{(0.015)}$ \\
 &  & Repeated CV & 0.508$_{(0.015)}$ & 0.525$_{(0.015)}$ & 0.511$_{(0.015)}$ \\
 &  & EC-CV & 0.496$_{(0.015)}$ & 0.519$_{(0.015)}$ & 0.508$_{(0.015)}$ \\
 & $s=2.5$ & Usual CV & 0.675$_{(0.027)}$ & 0.693$_{(0.027)}$ & 0.682$_{(0.027)}$ \\
 &  & Repeated CV & 0.672$_{(0.027)}$ & 0.694$_{(0.027)}$ & 0.680$_{(0.027)}$ \\
 &  & EC-CV & 0.658$_{(0.027)}$ & 0.686$_{(0.027)}$ & 0.669$_{(0.027)}$ \\
 & $s=3.0$ & Usual CV & 0.877$_{(0.052)}$ & 0.889$_{(0.052)}$ & 0.884$_{(0.052)}$ \\
 &  & Repeated CV & 0.876$_{(0.052)}$ & 0.892$_{(0.052)}$ & 0.884$_{(0.052)}$ \\
 &  & EC-CV & 0.867$_{(0.052)}$ & 0.884$_{(0.052)}$ & 0.873$_{(0.052)}$ \\
\midrule
$n_{\mathrm{train}}=400$ & $s=2.0$ & Usual CV & 0.342$_{(0.009)}$ & 0.348$_{(0.009)}$ & 0.344$_{(0.009)}$ \\
 &  & Repeated CV & 0.343$_{(0.009)}$ & 0.348$_{(0.009)}$ & 0.344$_{(0.009)}$ \\
 &  & EC-CV & 0.340$_{(0.009)}$ & 0.346$_{(0.009)}$ & 0.342$_{(0.009)}$ \\
 & $s=2.5$ & Usual CV & 0.465$_{(0.013)}$ & 0.474$_{(0.013)}$ & 0.469$_{(0.013)}$ \\
 &  & Repeated CV & 0.465$_{(0.013)}$ & 0.473$_{(0.013)}$ & 0.467$_{(0.013)}$ \\
 &  & EC-CV & 0.460$_{(0.013)}$ & 0.471$_{(0.013)}$ & 0.465$_{(0.013)}$ \\
 & $s=3.0$ & Usual CV & 0.604$_{(0.018)}$ & 0.611$_{(0.018)}$ & 0.608$_{(0.018)}$ \\
 &  & Repeated CV & 0.604$_{(0.018)}$ & 0.610$_{(0.018)}$ & 0.608$_{(0.018)}$ \\
 &  & EC-CV & 0.600$_{(0.018)}$ & 0.609$_{(0.018)}$ & 0.606$_{(0.018)}$ \\
\bottomrule
\end{tabular}
\par\medskip
\begin{minipage}{\linewidth}
\raggedright \textit{Note.} Each entry is the average over 500 replications, with the standard error in parentheses. RMSE denotes root mean squared error. CV denotes cross-validation, and EC-CV denotes electoral college cross-validation.
\end{minipage}
\end{table}

\subsection{Scalability with sample size}

\begin{figure}[!htbp]
\centering
\includegraphics[width=0.95\linewidth]{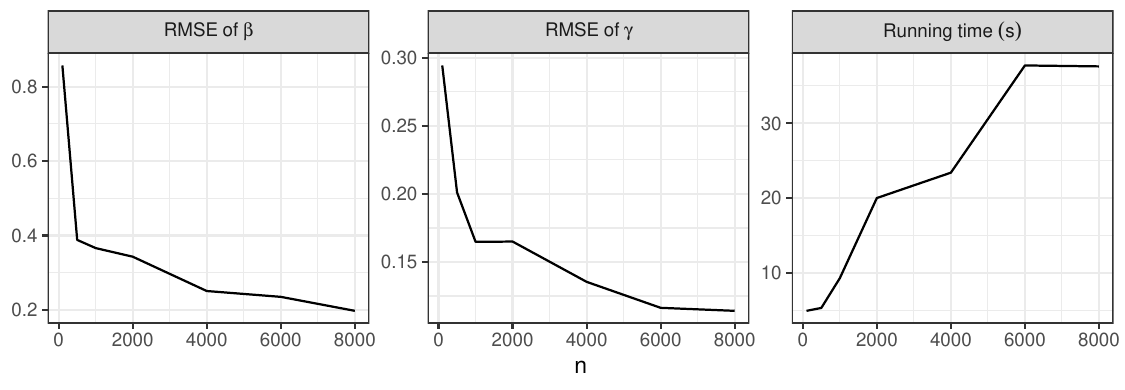}
\caption{Estimation errors and run time of SAFE as the sample size $n$ increases, averaged over 50 replications.}
\label{fig:n_mse_time}
\end{figure}

Finally, we examine the run time of SAFE. We use the correct sign vector and $s=2.5$, and we increase $n$ from $100$ to $8000$. Figure~\ref{fig:n_mse_time} shows the estimation errors and the run time, averaged over 50 replications. The run time is that of the whole procedure on a single CPU core, which includes EC-CV with $V=5$ and $N=24$ over the 22 candidate values of $\lambda$ and the final fit. The whole procedure takes about 5 seconds when $n=100$ and about 38 seconds when $n=8000$. Thus, the run time grows slowly with the sample size over this range, and SAFE is feasible for portfolios with thousands of policies.

\section{Real data application}\label{sec:real}

In this section, we apply SAFE to the property losses insured by the LGPIF, most of which arise from weather-related perils \citep{frees2018lda}. We fit the model to the losses from 2006 to 2009, and examine whether the estimated coefficients are aligned and how well SAFE predicts the losses in 2010, as compared with the frequency-severity model, XGBoost, and HDtweedie.

    The LGPIF is a public insurance pool that provides property coverage to local government entities,
including counties, cities, towns, villages, school districts, and miscellaneous entities such as
library boards. The data are publicly available through the open actuarial text \emph{Loss Data
Analytics} \citep{frees2018lda}, and have been used to study the dependence between frequency and
severity; see \citet{frees2016multivariate} for a more detailed discussion. Losses covered by the
fund arise largely from weather-related perils such as hail, wind, lightning, and water damage. The unit of observation is an entity-year. Specifically,
for each entity-year, the frequency $k_i$ is the number of building and contents claims, and the
response $y_i$ is the total claim amount, measured in thousands of U.S.\ dollars. The data contain
1,227 entities observed from 2006 to 2010. The losses have
many zeros and are highly right-skewed. In the training period, $72\%$ of entity-years record no
claim, the median average claim amount among entity-years with at least one claim is about \$4.6
thousand, and the largest annual loss is about \$12.9 million. The predictors are listed in
Table~\ref{tab:lgpif-vars}. The predictors are not highly correlated, and the largest absolute correlation in the training data is $0.56$. Furthermore, all predictors
are standardized using the mean and standard deviation of the training sample, and an intercept is
included in both components with $u_{\text{int}} = 0$.

\begin{table}[!htbp]
\centering\singlespacing\renewcommand{\arraystretch}{1.08}
\caption{Predictors used in the LGPIF analysis.}
\label{tab:lgpif-vars}
\begin{tabular}{ll}
\toprule
Variable & Description \\
\midrule
LnCoverage    & Log building and contents coverage (\$ millions) \\
lnDeduct      & Log deductible \\
NoClaimCredit & No-claim credit indicator \\
Fire5         & Fire protection class below 5 \\
TypeCounty    & Entity type: county \\
TypeMisc      & Entity type: miscellaneous \\
TypeSchool    & Entity type: school district \\
TypeTown      & Entity type: town \\
TypeVillage   & Entity type: village \\
AC05, AC10, AC15 & Alarm credit of $5\%$, $10\%$, and $15\%$ \\
\bottomrule
\end{tabular}
\par\medskip
\begin{minipage}{\linewidth}
\raggedright \textit{Note.} The reference levels are city for entity type and
no alarm credit for the alarm-credit indicators. LGPIF denotes the Wisconsin Local Government Property Insurance Fund.
\end{minipage}
\end{table}

    We fix a single sign vector before fitting the model. For the amount of
insurance, we set $u_{\text{LnCoverage}} = 1$. An entity with a larger insured value has more property exposed to loss, so it is expected to have more claims. A more valuable building can also have a larger loss from a single event, such as a storm or a fire, so the claim severity is not expected to decrease with the amount of insurance. In contrast, for the deductible, we set $u_{\text{lnDeduct}} = -1$. If an entity raises its deductible, small losses no longer generate claims, which reduces the number of claims. For loss distributions with an increasing mean excess function, which is typical of heavy-tailed losses \citep{klugman2012loss}, the payments on the remaining claims are expected to be larger. This truncation effect
supports opposite signs in the frequency and severity components. The remaining predictors are
assigned $u_j = 0$, since their directional impact on the two components is less clear a priori,
and their coefficients are not penalized. Both expected sign relationships are motivated by how the coverage works and not by this data set.

    We fit the SAFE model to the 2006--2009 data ($n = 4{,}529$, of which $1{,}276$ entity-years
have at least one claim), and the held-out 2010 data ($n = 1{,}110$, of which $403$ have at least
one claim) are used only for the final predictive evaluation and are not used to choose $\lambda$.
Before fitting SAFE, we examine the unpenalized frequency-severity fit, which corresponds to
$\mathbf{u} = \mathbf{0}$. The deductible coefficients ($-0.115$ and $0.355$) are already aligned with the
opposite-sign relationship. However, the coverage coefficients
($\widehat\beta_{\text{LnCoverage}} = 2.355$ and $\widehat\gamma_{\text{LnCoverage}} = -0.892$) are misaligned, because
the amount of insurance has a same-sign relationship. The tuning parameter $\lambda$ is chosen from
the grid $\{10^{-6}, 10^{-5.75}, \ldots, 10^{2}\}$ by EC-CV with 24 repetitions of 5-fold
CV. The maximum likelihood estimate of the shape parameter is $\widehat{\alpha}=0.159$. Following Algorithm~\ref{alg:alt_min}, for each value of $\lambda$ the $\boldsymbol\beta$- and $\boldsymbol\gamma$-updates alternate until no coefficient changes by more than $10^{-7}$. The selected value is $\lambda = 0.562$. At the selected value, the average CV error
is $74.98$, compared with $91.43$ for the smallest value on the grid, at which the penalty is
effectively inactive.

    Table~\ref{tab:lgpif-coef} reports the SAFE estimates together with the estimates of the
frequency-severity model. Because all predictors, including the binary indicators, are standardized, each
coefficient describes the effect of a one-standard-deviation change in the corresponding
predictor. For a binary indicator, this is not the change from zero to one.

\begin{table}[!htbp]
\centering\singlespacing\renewcommand{\arraystretch}{1.08}
\caption{Coefficient estimates for the LGPIF analysis.}
\label{tab:lgpif-coef}
\begin{tabular}{lrrrrr}
\toprule
 & & \multicolumn{2}{c}{SAFE} & \multicolumn{2}{c}{Frequency-severity} \\
Variable & $u$ & $\widehat\beta$ & $\widehat\gamma$ & $\widehat\beta$ & $\widehat\gamma$ \\
\midrule
Intercept     &  0 & $-1.643$ &  $2.448$ & $-1.643$ &  $2.830$ \\
LnCoverage    &  1 &  $2.355$ &  $0.000$ &  $2.355$ & $-0.892$ \\
lnDeduct      & $-1$ & $-0.115$ &  $0.152$ & $-0.115$ &  $0.355$ \\
NoClaimCredit &  0 & $-0.328$ &  $0.114$ & $-0.328$ &  $0.079$ \\
Fire5         &  0 & $-0.093$ & $-0.018$ & $-0.093$ &  $0.125$ \\
TypeCounty    &  0 & $-0.002$ &  $0.005$ & $-0.002$ &  $0.157$ \\
TypeMisc      &  0 & $-0.456$ & $-0.069$ & $-0.456$ & $-0.107$ \\
TypeSchool    &  0 & $-0.104$ & $-0.104$ & $-0.104$ & $-0.078$ \\
TypeTown      &  0 &  $0.480$ &  $0.114$ &  $0.480$ & $-0.388$ \\
TypeVillage   &  0 &  $0.364$ & $-0.122$ &  $0.364$ & $-0.324$ \\
AC05          &  0 & $-0.043$ &  $0.008$ & $-0.043$ & $-0.011$ \\
AC10          &  0 & $-0.051$ & $-0.040$ & $-0.051$ & $-0.032$ \\
AC15          &  0 &  $0.053$ & $-0.065$ &  $0.053$ &  $0.012$ \\
\bottomrule
\end{tabular}
\par\medskip
\begin{minipage}{\linewidth}
\raggedright \textit{Note.} LGPIF denotes the Wisconsin Local Government Property Insurance Fund. The column $u$ gives the sign vector, and $\widehat\beta$ and $\widehat\gamma$ are the frequency and severity coefficients, respectively.
\end{minipage}
\end{table}

    The fitted SAFE model shows how the sign-aligned penalty reshapes the relationship
between the frequency and severity components for the amount of insurance. Without the expected sign relationships, the coverage
coefficient is strongly positive in the frequency component but negative in the severity
component, suggesting that entities with more insured property file more claims but smaller ones.
This pattern is difficult to reconcile with actuarial reasoning and would be hard to explain in a model review, where the results are expected to be consistent with the expected direction of each variable \citep{naic2020predictive}. It is consistent with the
frequency component absorbing the exposure effect, since large entities file many claims, a substantial
share of which are small. Under SAFE, the severity coefficient for LnCoverage is set to zero, while
the frequency coefficient remains $2.355$, so that the conflict between the two components is
removed. Specifically, SAFE excludes the effect of the amount of insurance on the claim severity after adjusting for the other covariates. The zero estimate is not evidence that the true effect is zero. Without the penalty, the severity coefficient is negative, which conflicts with the same-sign relationship. The selected penalty is strong enough to move it to the boundary between aligned and misaligned pairs, but not beyond it. The change matters for ratemaking, because the coefficient of LnCoverage for the expected loss, $\widehat\beta_{\text{LnCoverage}}+\widehat\gamma_{\text{LnCoverage}}$, increases from $1.463$ to $2.355$. With the other predictors fixed, a one-standard-deviation increase in the log coverage multiplies the expected loss by about $10.5$ under SAFE, compared with about $4.3$ under the frequency-severity model. Furthermore, because the conflict is
resolved through the severity component, the frequency coefficients of SAFE coincide with those
obtained without the expected sign relationships.

    Because LnCoverage no longer enters the severity component, the severity coefficients of
covariates correlated with the amount of insurance adjust accordingly. Specifically, the severity
coefficient of the deductible decreases from $0.355$ to $0.152$, since the log deductible and the
log coverage are positively correlated (correlation $0.55$ in the training data), but it remains positive while the frequency coefficient is negative, so the pair is still
aligned, consistent
with the truncation effect of the deductible. Similarly, towns, whose entities tend to have less
insured property (correlation $-0.56$ with the log coverage), now have a positive severity
coefficient ($0.114$, compared with $-0.388$ without the expected sign relationships), and the severity coefficient of the
fire-class indicator changes from $0.125$ to $-0.018$. Among the remaining predictors, entities
with a no-claim credit have fewer claims and slightly larger claims, towns and villages have more
claims than cities, and miscellaneous entities and school districts have fewer claims. In contrast,
the alarm-credit indicators have small coefficients in both components.

    To further assess the practical performance, we compare the proposed SAFE model with XGBoost
\citep{chen2016xgboost} with a Tweedie objective (variance power $1.5$, depth $3$, learning rate
$0.05$, number of rounds chosen by 5-fold CV), HDtweedie \citep{qian2016tweedie} with
variance power $1.5$ and $\lambda$ chosen by 5-fold CV, and the frequency-severity model, which is SAFE with $\mathbf{u}=\mathbf{0}$. All
methods use the same training data and standardized predictors. SAFE is tuned by EC-CV and its two competitors by 5-fold CV, so the comparison with XGBoost and HDtweedie concerns the whole procedures and not the penalty alone. Because the test losses are
dominated by a small number of very large claims, we report the RMSE on both the
original scale and the $\log(1+y)$ scale in Table~\ref{tab:lgpif-rmse}.

\begin{table}[!htbp]
\centering\singlespacing\renewcommand{\arraystretch}{1.08}
\caption{Prediction performance on the LGPIF 2010 test set.}
\label{tab:lgpif-rmse}
\begin{tabular}{lcc}
\toprule
Model & Test RMSE & Test RMSE, $\log(1+y)$ \\
\midrule
SAFE              & 411.73 & 1.553 \\
XGBoost           & 422.88 & 1.615 \\
HDtweedie         & 424.86 & 1.788 \\
Frequency-severity model & 415.40 & 1.621 \\
\bottomrule
\end{tabular}
\par\medskip
\begin{minipage}{\linewidth}
\raggedright \textit{Note.} LGPIF denotes the Wisconsin Local Government Property Insurance Fund. RMSE denotes root mean squared error; $y$ is total loss in thousands of U.S. dollars.
\end{minipage}
\end{table}

    SAFE attains the lowest test RMSE on both scales. On the $\log(1+y)$ scale, its RMSE is $4.2\%$ lower than that of the frequency-severity model, $3.8\%$ lower than that of XGBoost, and $13.1\%$ lower than that of HDtweedie. To assess whether the differences are
systematic, we compute paired bootstrap confidence intervals for the difference in mean squared
error between each competitor and SAFE, resampling the 1,110 test entities 10,000 times. On the
$\log(1+y)$ scale, SAFE improves significantly on all three competitors. The improvement over the
frequency-severity model is $0.217$ with $95\%$ confidence interval $[0.150,\allowbreak 0.284]$, the improvement over
XGBoost is $0.197$ with interval $[0.099,\allowbreak 0.289]$, and the improvement over HDtweedie is $0.787$ with
interval $[0.666,\allowbreak 0.910]$. On the original scale, SAFE again has the smallest error. However, none of the
differences is statistically distinguishable from zero, because the three largest test losses
account for $97\%$ of the squared error of the frequency-severity model. These results indicate that, when
an unpenalized fit has a misaligned pair, the sign-aligned
penalty can improve the out-of-sample prediction of the frequency-severity model, while
also producing aligned coefficients.

Overall, the application shows the competitive performance of SAFE. With the expected sign relationship for the amount of insurance, SAFE removes the sign conflict of the unpenalized fit, and it attains the smallest test error among all methods considered. The effect of the expected sign relationships is fully visible in Table~\ref{tab:lgpif-coef}, which reports the estimates with and without them. The expected sign relationship for the deductible is not binding, because the pair is aligned in both fits, and the expected sign relationship for the amount of insurance sets the severity coefficient of LnCoverage to zero without making it positive. Thus, SAFE is useful when the unpenalized fit has misaligned pairs. On the other hand, when all pairs in the unpenalized fit are already aligned, the penalty in \eqref{eq:opt} is zero at the unpenalized solution, and SAFE coincides with the unpenalized fit.

\section{Discussion} \label{sec:discussion}

In this paper, we have developed SAFE, a frequency-severity model that uses expected sign relationships in estimation. An expected sign relationship records documented knowledge on whether a covariate affects the claim frequency and the claim severity in the same direction or in opposite directions. The core of SAFE is the sign-aligned penalty, which penalizes misaligned pairs of coefficients. As an expected sign relationship may not hold for the data at hand, we let the data decide the strength of this penalty. Thus, SAFE encourages the estimated coefficients to be aligned, but it still allows a misaligned pair when the data do not support the expected sign relationship. Notably, in the simulations, SAFE improves the coefficient estimates and the predicted claim amounts of the frequency-severity model even when the sign vector is incomplete or partly wrong. In our real data application, SAFE removes the misalignment in the estimates for the amount of insurance, and it has smaller prediction errors than XGBoost and HDtweedie. Furthermore, we have developed an efficient algorithm for SAFE and studied its convergence, and we have implemented it in the R package \texttt{SAFEPG} and in a Python package with the same name.

SAFE uses the expected sign relationships in a way that supports the review of a model in a regulated setting. These relationships, which are documented before the model is fitted, can be filed together with the model, and the data determine how much they matter. Since the fitted model keeps the form of a GLM, its coefficients can be reported side by side with those estimated without the expected sign relationships, as in Table~\ref{tab:lgpif-coef}, so that a regulator can see what difference the relationships make.

SAFE is motivated by the need for explainable models of climate-related losses, but it is not limited to them. The two examples of expected sign relationships in Section~\ref{sec:intro} are from homeowners insurance and auto insurance, and the expected sign relationships in our real data application are for the amount of insurance and the deductible, which are common covariates in property insurance. Hence, SAFE can be used wherever the frequency-severity model is used.

There are several directions for future work. SAFE uses the same $\lambda$ for all the expected sign relationships, although the supporting evidence may be stronger for some covariates than for others. A natural extension is to let the strength of the penalty differ across covariates. Another direction worth pursuing is a penalty that focuses on the tail of the loss distribution, which may improve the prediction of the expected shortfall. The sign-aligned penalty can also be added to models that allow for dependence between the claim frequency and the claim severity \citep{czado2012mixed,garrido2016generalized}. In addition, when there are many covariates, a sparse penalty such as the lasso \citep{tibshirani1996regression} can be added to SAFE to select the covariates. Finally, the sign-aligned penalty can be used with neural networks. For example, LassoNet \citep{lemhadri2021lassonet} keeps a linear coefficient for each covariate in addition to its hidden layers, and the sign-aligned penalty can be applied to these coefficients in a frequency network and a severity network.

\bigskip
\noindent\textbf{Data availability statement.} The LGPIF data analyzed in Section~\ref{sec:real} are publicly available through the open actuarial text \emph{Loss Data Analytics} \citep{frees2018lda} at \url{https://openacttexts.github.io/Loss-Data-Analytics/}, and the data in Section~\ref{sec:simu} are simulated as described there. 

\medskip
\noindent\textbf{Financial support.} The authors gratefully acknowledge the generous support of the Society of Actuaries (SOA) Catastrophe and Climate Strategic Research Program for the project ``A Novel SAFE Model for Predicting Climate-Related Extreme Losses,'' awarded under the SOA Research Executive Committee's 2023 Emerging Issues Research Request for Proposals.

\medskip
\noindent\textbf{Acknowledgements.} The authors thank the SOA Project Oversight Group for its helpful comments on this project. The author order is alphabetical, and all authors contributed equally to the work. The authors used Claude Opus 5.5 and Claude Opus 5.6 (Anthropic, accessed at \url{https://claude.ai} in December 2026) to polish the language and format the manuscript for submission. The authors are fully responsible for the scientific content of the paper.

\medskip
\noindent\textbf{Competing interests.} The authors have no competing interests.

\begingroup\setstretch{1.1}

\endgroup

\appendix
\makeatletter
\renewcommand{\@seccntformat}[1]{Appendix~\csname the#1\endcsname\quad}
\makeatother

\section{Technical proofs}\label{app:proofs}

\begin{proof}[Proof of Lemma~\ref{lem:soft-thresh}]
Let $c=u\gamma$ and $h(\beta)=\frac{1}{2}(\beta-w)^2+\eta(-c\beta)_+$. By the strict convexity of $h$, any point $\beta$ satisfying $0\in\partial h(\beta)$ is its unique minimizer.

First, suppose that $wc\geq0$. Then \[h(w)=\eta(-cw)_+=0\leq h(\beta)\] for every $\beta$, implying that the unique minimizer is $w$.

Next, suppose that $wc<0$, in which case $c\neq0$ and $\operatorname{sgn}(c)=-\operatorname{sgn}(w)$. For any $\beta$ satisfying $\operatorname{sgn}(\beta)=\operatorname{sgn}(w)$, we have $-c\beta>0$. Consequently, $h$ is differentiable at such points, with \[h'(\beta)=\beta-w-\eta c=\beta-\operatorname{sgn}(w)(|w|-\eta|c|).\] If $|w|>\eta|c|$, then $h'(\beta)=0$ at $\beta=\operatorname{sgn}(w)(|w|-\eta|c|)$. Since this point has the same sign as $w$, it satisfies the first-order optimality condition and is therefore the unique minimizer. If $|w|\leq\eta|c|$, the subdifferential of $h$ at zero is the interval with endpoints $-w$ and $-w-\eta c$. Since $w$ and $-c$ have the same sign and $|w|\leq\eta|c|$, this interval contains zero, establishing that zero is the unique minimizer. Combining these two cases, we conclude that, when $wc<0$, the unique minimizer is $\operatorname{sgn}(w)(|w|-\eta|u\gamma|)_+=\tilde{S}_{\eta,\gamma,u}(w)$.
\end{proof}

\begin{proof}[Proof of Theorem~\ref{thm:safe-inexact-alternating}]
The function $F$ is continuous. Its restriction to the nonempty compact
set $\mathcal M_0$ therefore attains a finite minimum. Every point outside
$\mathcal M_0$ has objective value greater than $F(z^0)$, so this minimum
is also the global minimum $F_*$. Similarly, each block subproblem through
a point of $\mathcal M_0$ attains its minimum in the corresponding compact
slice of $\mathcal M_0$.

Set
\[
F_t=F(z^t),\qquad
H_t=F(\boldsymbol\beta^{t+1},\boldsymbol\gamma^t).
\]
By \eqref{eq:safe-blockwise-descent},
$F_{t+1}\leq H_t\leq F_t$.
Consequently, all outer and intermediate iterates remain in
$\mathcal M_0$, and $F_t$ decreases to a finite limit $F_\infty\geq F_*$.
This proves part~(i).

The first inequality in \eqref{eq:safe-inexact-block-updates} gives
\begin{equation}
\mathcal D_\beta(z^t)
\leq F_t-H_t+\varepsilon_{1,t}
\leq F_t-F_{t+1}+\varepsilon_{1,t}.
\label{eq:safe-beta-gap-descent}
\end{equation}
The last inequality uses $F_{t+1}\leq H_t$. For $t\geq1$, the preceding
$\boldsymbol\gamma$-update also gives
\begin{equation}
\mathcal D_\gamma(z^t)\leq\varepsilon_{2,t-1}.
\label{eq:safe-gamma-gap-error}
\end{equation}
Moreover,
$\mathcal D_\gamma(z^0)\leq F_0-F_*=\Delta_0$.
Summing \eqref{eq:safe-beta-gap-descent} and
\eqref{eq:safe-gamma-gap-error}, with an empty sum interpreted as zero,
yields
\begin{align}
\sum_{t=0}^{T-1}\mathcal D(z^t)
&\leq F_0-F_T+\mathcal D_\gamma(z^0)
+\sum_{t=0}^{T-1}\varepsilon_{1,t}+\sum_{t=0}^{T-2}\varepsilon_{2,t}
\nonumber\\
&\leq2\Delta_0+\sum_{t=0}^{T-1}(\varepsilon_{1,t}+\varepsilon_{2,t}).
\label{eq:safe-sharp-sum-bound}
\end{align}
Dividing by $T$ proves \eqref{eq:safe-inexact-gap-rate}.

Now suppose that $\varepsilon_t\to0$. Since $\varepsilon_{1,t},\varepsilon_{2,t}\geq0$, both error
sequences tend to zero. The convergence of $F_t$ implies
$F_t-F_{t+1}\to0$. Equations
\eqref{eq:safe-beta-gap-descent} and
\eqref{eq:safe-gamma-gap-error} therefore give
$\mathcal D_\beta(z^t)\to0$ and $\mathcal D_\gamma(z^t)\to0$.

Let $z^{t_m}\to z^\star$ be any convergent subsequence.
For every fixed $\mathbf b,\mathbf g\in\mathbb R^p$,
\begin{align*}
F(z^{t_m})
&\leq F(\mathbf b,\boldsymbol\gamma^{t_m})
+\mathcal D_\beta(z^{t_m}),\\
F(z^{t_m})
&\leq F(\boldsymbol\beta^{t_m},\mathbf g)
+\mathcal D_\gamma(z^{t_m}).
\end{align*}
Passing to the limit and using continuity gives
\begin{equation}
F(z^\star)\leq F(\mathbf b,\boldsymbol\gamma^\star),
\qquad
F(z^\star)\leq F(\boldsymbol\beta^\star,\mathbf g)
\quad\text{for all }\mathbf b,\mathbf g\in\mathbb R^p.
\label{eq:safe-limit-block-minimality}
\end{equation}
Thus $z^\star$ minimizes $F$ with respect to each block separately.

It remains to establish joint Clarke stationarity. For
$z=(\boldsymbol\beta,\boldsymbol\gamma)$, define
\[
A_j(z)=
\begin{cases}
\{1\},&-u_j\beta_j\gamma_j>0,\\
[0,1],&-u_j\beta_j\gamma_j=0,\\
\{0\},&-u_j\beta_j\gamma_j<0.
\end{cases}
\]
Each fixed-block objective is convex. Hence
\eqref{eq:safe-limit-block-minimality} implies the existence of
$\eta_j^\beta,\eta_j^\gamma\in A_j(z^\star)$ such that, for every $j$,
\begin{equation}
\bigl[\nabla f_\beta(\boldsymbol\beta^\star)\bigr]_j
-\lambda u_j\gamma_j^\star\eta_j^\beta=0,
\qquad
\bigl[\nabla f_\gamma(\boldsymbol\gamma^\star)\bigr]_j
-\lambda u_j\beta_j^\star\eta_j^\gamma=0.
\label{eq:safe-limit-block-conditions}
\end{equation}
The joint objective is a finite maximum of continuously differentiable
functions, since
\[
F(z)=f_\beta(\boldsymbol\beta)+f_\gamma(\boldsymbol\gamma)
+\max_{\mathbf s\in\{0,1\}^p}
\lambda\sum_{j=1}^p s_j(-u_j\beta_j\gamma_j).
\]
Its Clarke subdifferential is therefore
\begin{equation}
\partial_C F(z)=
\left\{
\begin{pmatrix}
\nabla f_\beta(\boldsymbol\beta)
-\lambda\mathbf u\odot\boldsymbol\gamma\odot\boldsymbol\theta\\
\nabla f_\gamma(\boldsymbol\gamma)
-\lambda\mathbf u\odot\boldsymbol\beta\odot\boldsymbol\theta
\end{pmatrix}
:\theta_j\in A_j(z),\ j=1,\ldots,p
\right\},
\label{eq:safe-joint-Clarke-formula}
\end{equation}
where $\odot$ denotes componentwise multiplication.

We may select a common multiplier $\theta_j$ for the two equations in
\eqref{eq:safe-limit-block-conditions}. If
$-u_j\beta_j^\star\gamma_j^\star\neq0$, the set $A_j(z^\star)$ is a
singleton, so the block multipliers already agree. If $u_j=0$ or
$\beta_j^\star=\gamma_j^\star=0$, both penalty derivatives vanish and we
take $\theta_j=0$. In the remaining cases,
$u_j\neq0$ and exactly one coefficient is zero. When
$\beta_j^\star=0$, take $\theta_j=\eta_j^\beta$, since the penalty derivative
in the $\boldsymbol\gamma$-equation is zero. When
$\gamma_j^\star=0$, take $\theta_j=\eta_j^\gamma$, since the penalty derivative
in the $\boldsymbol\beta$-equation is zero. Thus a common vector
$\boldsymbol\theta$ satisfies both block equations and belongs to the
index set in \eqref{eq:safe-joint-Clarke-formula}. It follows that
$\mathbf0\in\partial_C F(z^\star)$. Since the accumulation point was
arbitrary, part~(iii) follows.
\end{proof}

\begin{corollary}
\label{cor:safe-inexact-pg-rate}
Under the assumptions of Theorem~\ref{thm:safe-inexact-alternating}, there
exists $\bar d>0$ such that the following statement holds for every fixed
$d\in(0,\bar d]$. For $z=(\boldsymbol\beta,\boldsymbol\gamma)$, define
\begin{align*}
G_{\beta,d}(z)
&=\frac1d\left[\boldsymbol\beta-\operatorname{prox}_{dP(\cdot,\boldsymbol\gamma)}
\{\boldsymbol\beta-d\nabla f_\beta(\boldsymbol\beta)\}\right],\\
G_{\gamma,d}(z)
&=\frac1d\left[\boldsymbol\gamma-\operatorname{prox}_{dP(\boldsymbol\beta,\cdot)}
\{\boldsymbol\gamma-d\nabla f_\gamma(\boldsymbol\gamma)\}\right],\\
\mathcal R_d(z)^2
&=\|G_{\beta,d}(z)\|_2^2+\|G_{\gamma,d}(z)\|_2^2.
\end{align*}
Both mappings are evaluated at the same point $z$.
Then
\begin{equation}
\mathcal R_d(z)^2\leq\frac2d\mathcal D(z)
\qquad\text{for every }z\in\mathcal M_0.
\label{eq:safe-mapping-gap}
\end{equation}
Consequently, for every $T\geq1$,
\begin{equation}
\min_{0\leq t<T}\mathcal R_d(z^t)^2
\leq\frac{2}{dT}
\left\{2\Delta_0+\sum_{t=0}^{T-1}\varepsilon_t\right\}.
\label{eq:safe-mapping-rate}
\end{equation}
If $\sum_{t=0}^\infty\varepsilon_t<\infty$, then
$\min_{0\leq t<T}\mathcal R_d(z^t)=O(T^{-1/2})$.
If merely $\varepsilon_t\to0$, then $\mathcal R_d(z^t)\to0$.
\end{corollary}

\begin{proof}
Compactness and continuity imply that the constants
\begin{align*}
R&=\max_{z\in\mathcal M_0}
\max\{\|\boldsymbol\beta\|_2,\|\boldsymbol\gamma\|_2\},\\
M&=\max_{z\in\mathcal M_0}
\max\{\|\nabla f_\beta(\boldsymbol\beta)\|_2,
\|\nabla f_\gamma(\boldsymbol\gamma)\|_2\}
\end{align*}
are finite. Let $L<\infty$ bound the operator norms of both
$\nabla^2 f_\beta$ and $\nabla^2 f_\gamma$ on the closed Euclidean ball of
radius $R+M+1$, and set $\bar d=1/\max\{1,L\}$.

Fix $z\in\mathcal M_0$ and $d\in(0,\bar d]$. Consider the
$\boldsymbol\beta$-block and write
$x=\boldsymbol\beta$, $g=f_\beta$, and
$h(\cdot)=P(\cdot,\boldsymbol\gamma)$.
The function $h$ is convex, nonnegative, and minimized at zero.
Therefore $\operatorname{prox}_{dh}(0)=0$. By nonexpansiveness of the
convex proximal mapping, the point
\[
p_d=\operatorname{prox}_{dh}\{x-d\nabla g(x)\}
\]
satisfies
\[
\|p_d\|_2\leq\|x-d\nabla g(x)\|_2\leq R+M.
\]
The segment joining $x$ and $p_d$ lies in the ball used to define $L$.
Taylor's inequality and $dL\leq1$ consequently give
\begin{equation}
g(p_d)\leq g(x)+\nabla g(x)^\top(p_d-x)
+\frac1{2d}\|p_d-x\|_2^2.
\label{eq:safe-local-majorization}
\end{equation}
Define the proximal surrogate
\[
Q(v)=\nabla g(x)^\top(v-x)+\frac1{2d}\|v-x\|_2^2+h(v).
\]
Its unique minimizer is $p_d$, and its $1/d$-strong convexity implies
\[
Q(x)-Q(p_d)\geq\frac1{2d}\|x-p_d\|_2^2.
\]
Combining this inequality with \eqref{eq:safe-local-majorization} yields
\[
\mathcal D_\beta(z)
\geq F(\boldsymbol\beta,\boldsymbol\gamma)-F(p_d,\boldsymbol\gamma)
\geq\frac1{2d}\|x-p_d\|_2^2
=\frac d2\|G_{\beta,d}(z)\|_2^2.
\]
The same argument applies to the $\boldsymbol\gamma$-block. Adding the
two inequalities establishes \eqref{eq:safe-mapping-gap}.
Combining it with
\eqref{eq:safe-sharp-sum-bound} proves \eqref{eq:safe-mapping-rate}.
The remaining conclusions follow from summability of the error sequence
and, respectively, part~(iii) of Theorem~\ref{thm:safe-inexact-alternating}.
\end{proof}

\section{Properties of the tuning parameter}\label{app:lambda}

This appendix states and proves the properties of $\lambda$ that are discussed in Section~\ref{sec:objective}. Let $z=(\boldsymbol\beta,\boldsymbol\gamma)$ and
\[
W(z)=\sum_{j=1}^p(-u_j\beta_j\gamma_j)_+,
\qquad
F_\lambda(z)=-\ell(z)+\lambda W(z),
\]
so that $F_\lambda$ is the objective function in \eqref{eq:opt}. The following lemma establishes how the solutions depend on $\lambda$. Dividing $-\ell$ by $n$ does not change the results.

\begin{lemma}
\label{lem:lambda-path}\leavevmode
\begin{enumerate}
\item[(i)] Let $0\leq\lambda_1<\lambda_2$. If $z_1$ minimizes $F_{\lambda_1}$ and $z_2$ minimizes $F_{\lambda_2}$, then $W(z_2)\leq W(z_1)$.
\item[(ii)] If $\widehat z$ minimizes $-\ell$ and $W(\widehat z)=0$, then $\widehat z$ minimizes $F_\lambda$ for every $\lambda\geq0$.
\item[(iii)] Suppose that the level sets of $-\ell$ are bounded. Let $\lambda_m\to\infty$, and let $z_m$ minimize $F_{\lambda_m}$. Then the sequence $\{z_m\}$ is bounded, and every accumulation point of it solves problem \eqref{eq:hard}.
\end{enumerate}
\end{lemma}

\begin{proof}
For part~(i), we have $F_{\lambda_1}(z_1)\leq F_{\lambda_1}(z_2)$ and $F_{\lambda_2}(z_2)\leq F_{\lambda_2}(z_1)$. Adding the two inequalities gives $(\lambda_2-\lambda_1)\{W(z_2)-W(z_1)\}\leq0$, which proves the result.

For part~(ii), since $W\geq0$, we have
\[
F_\lambda(z)\geq-\ell(z)\geq-\ell(\widehat z)=F_\lambda(\widehat z)
\]
for every $z$.

For part~(iii), let $z$ be a feasible point of problem \eqref{eq:hard}, so that $W(z)=0$. Then
\begin{equation}
-\ell(z_m)+\lambda_mW(z_m)=F_{\lambda_m}(z_m)\leq F_{\lambda_m}(z)=-\ell(z).
\label{eq:safe-lambda-limit}
\end{equation}
Since $W\geq0$, it follows that $-\ell(z_m)\leq-\ell(z)$. The level sets of $-\ell$ are closed and bounded, so $\{z_m\}$ is bounded and $-\ell$ has a finite minimum $\ell_*$. By \eqref{eq:safe-lambda-limit}, $0\leq W(z_m)\leq\{-\ell(z)-\ell_*\}/\lambda_m\to0$. Let $z^\star$ be an accumulation point of $\{z_m\}$. By continuity, $W(z^\star)=0$, so $z^\star$ is feasible for problem \eqref{eq:hard}. In addition, $-\ell(z^\star)\leq-\ell(z)$ for every feasible point $z$. Hence, $z^\star$ solves problem \eqref{eq:hard}.
\end{proof}

\section*{Author contact details}
\begingroup
\setlength{\parindent}{0pt}\setstretch{1.05}
\vspace*{0.3\baselineskip}
\begin{minipage}{\linewidth}
\textsc{Qian Tang}\\
School of Statistics, University of Minnesota\\
313 Ford Hall, 224 Church St SE, Minneapolis, MN 55455, USA\\
Department telephone: +1 612 625 8046, Fax: +1 612 624 8868\\
Email: \href{mailto:tang1015@umn.edu}{tang1015@umn.edu}
\end{minipage}\par\nobreak
\vspace{1.2\baselineskip}\nobreak
\begin{minipage}{\linewidth}
\textsc{Zhiwei Tong} (corresponding author)\\
Department of Statistics and Actuarial Science, The University of Iowa\\
241 Schaeffer Hall, 20 East Washington Street, Iowa City, IA 52242-1409, USA\\
Department telephone: +1 319 335 0712, Fax: +1 319 335 3017\\
Email: \href{mailto:zhiwei-tong@uiowa.edu}{zhiwei-tong@uiowa.edu}
\end{minipage}\par\nobreak
\vspace{1.2\baselineskip}\nobreak
\begin{minipage}{\linewidth}
\textsc{Boxiang Wang}\\
Department of Statistics and Actuarial Science, The University of Iowa\\
241 Schaeffer Hall, 20 East Washington Street, Iowa City, IA 52242-1409, USA\\
Department telephone: +1 319 335 0712, Fax: +1 319 335 3017\\
Email: \href{mailto:boxiang-wang@uiowa.edu}{boxiang-wang@uiowa.edu}
\end{minipage}\par
\endgroup

\begin{thebibliography}{}

\bibitem[\protect\citeauthoryear{{Actuarial Standards Board}}{{Actuarial
  Standards Board}}{2013}]{asb2013credibility}
Actuarial Standards Board (2013) \emph{Actuarial Standard of Practice No.~25: Credibility Procedures}. Washington, DC: Actuarial Standards Board. \url{https://www.actuarialstandardsboard.org/asops/credibility-procedures/}.

\bibitem[\protect\citeauthoryear{{Alabama Department of Insurance} and {Center
  for Risk and Insurance Research, University of Alabama}}{{Alabama Department
  of Insurance} and {Center for Risk and Insurance Research, University of
  Alabama}}{2025}]{aldoicrir2025fortified}
{\raggedright Alabama Department of Insurance and Center for Risk and Insurance Research, University of Alabama (2025) \emph{Performance of IBHS FORTIFIED Home Construction in Hurricane Sally}. Alabama Department of Insurance. \url{https://aldoi.gov/PDF/News/PerformanceIBHSFortifiedHomeConstructionHurricaneSally.pdf}.\par}

\bibitem[\protect\citeauthoryear{Bai, Torres, Wang, Zhao, Abad, and Vaca}{Bai
  et~al.}{2023}]{bai2023sign}
Bai, G., Torres, J., Wang, J., Zhao, L., Abad, C. and Vaca, C. (2023) Sign-regularized multi-task learning. In \emph{Proceedings of the 2023 SIAM International Conference on Data Mining (SDM)}, pp. 793--801. Philadelphia: SIAM.

\bibitem[\protect\citeauthoryear{Barzilai and Borwein}{Barzilai and
  Borwein}{1988}]{barzilai1988two}
Barzilai, J. and Borwein, J.M. (1988) Two-point step size gradient methods. \emph{IMA Journal of Numerical Analysis}, \textbf{8}(1), 141--148.

\bibitem[\protect\citeauthoryear{Beck and Teboulle}{Beck and
  Teboulle}{2009}]{BT09}
Beck, A. and Teboulle, M. (2009) A fast iterative shrinkage-thresholding algorithm with application to wavelet-based image deblurring. In \emph{2009 IEEE International Conference on Acoustics, Speech and Signal Processing}, pp. 693--696. IEEE.

\bibitem[\protect\citeauthoryear{Berghuijs, Woods, Hutton, and
  Sivapalan}{Berghuijs et~al.}{2016}]{berghuijs2016dominant}
Berghuijs, W.R., Woods, R.A., Hutton, C.J. and Sivapalan, M. (2016) Dominant flood generating mechanisms across the United States. \emph{Geophysical Research Letters}, \textbf{43}(9), 4382--4390.

\bibitem[\protect\citeauthoryear{Bornhuetter and Ferguson}{Bornhuetter and
  Ferguson}{1972}]{bornhuetter1972actuary}
Bornhuetter, R.L. and Ferguson, R.E. (1972) The actuary and IBNR. \emph{Proceedings of the Casualty Actuarial Society}, \textbf{59}, 181--195.

\bibitem[\protect\citeauthoryear{Bowen, Jensen, Thomson, Alarcon, Gunturi, and
  Kerschner}{Bowen et~al.}{2022}]{ga22}
Bowen, S., Jensen, V., Thomson, T., Alarcon, J.E., Gunturi, P. and Kerschner, B. (2022) \emph{Natural Catastrophe Report: Expert Analysis and Insurance Implications}. Gallagher Re.

\bibitem[\protect\citeauthoryear{B{\"u}hlmann and Gisler}{B{\"u}hlmann and
  Gisler}{2005}]{buhlmann2005course}
B{\"u}hlmann, H. and Gisler, A. (2005) \emph{A Course in Credibility Theory and its Applications}. Berlin: Springer.

\bibitem[\protect\citeauthoryear{Chen and Guestrin}{Chen and
  Guestrin}{2016}]{chen2016xgboost}
Chen, T. and Guestrin, C. (2016) XGBoost: A scalable tree boosting system. In \emph{Proceedings of the 22nd ACM SIGKDD International Conference on Knowledge Discovery and Data Mining}, pp. 785--794. New York: ACM.

\bibitem[\protect\citeauthoryear{Clarke}{Clarke}{1990}]{clarke1990optimization}
Clarke, F.H. (1990) \emph{Optimization and Nonsmooth Analysis}. Philadelphia: SIAM.

\bibitem[\protect\citeauthoryear{Czado, Kastenmeier, Brechmann, and Min}{Czado
  et~al.}{2012}]{czado2012mixed}
Czado, C., Kastenmeier, R., Brechmann, E.C. and Min, A. (2012) A mixed copula model for insurance claims and claim sizes. \emph{Scandinavian Actuarial Journal}, \textbf{2012}(4), 278--305.

\bibitem[\protect\citeauthoryear{De~Jong and Heller}{De~Jong and
  Heller}{2008}]{de2008generalized}
De Jong, P. and Heller, G.Z. (2008) \emph{Generalized Linear Models for Insurance Data}. Cambridge: Cambridge University Press.

\bibitem[\protect\citeauthoryear{Frees}{Frees}{2014}]{frees2014frequency}
Frees, E.W. (2014) Frequency and severity models. In \emph{Predictive Modeling Applications in Actuarial Science, Volume 1} (eds. E.W. Frees, R.A. Derrig and G. Meyers), pp. 138--164. Cambridge: Cambridge University Press.

\bibitem[\protect\citeauthoryear{Frees}{Frees}{2018}]{frees2018lda}
Frees, E.W. (2018) \emph{Loss Data Analytics}, 1st ed. Open Actuarial Textbooks. arXiv:1808.06718. \url{https://openacttexts.github.io/Loss-Data-Analytics/}.

\bibitem[\protect\citeauthoryear{Frees, Gao, and Rosenberg}{Frees
  et~al.}{2011}]{frees2011predicting}
Frees, E.W., Gao, J. and Rosenberg, M.A. (2011) Predicting the frequency and amount of health care expenditures. \emph{North American Actuarial Journal}, \textbf{15}(3), 377--392.

\bibitem[\protect\citeauthoryear{Frees, Lee, and Yang}{Frees
  et~al.}{2016}]{frees2016multivariate}
Frees, E.W., Lee, G. and Yang, L. (2016) Multivariate frequency-severity regression models in insurance. \emph{Risks}, \textbf{4}(1), 4.

\bibitem[\protect\citeauthoryear{Garrido, Genest, and Schulz}{Garrido
  et~al.}{2016}]{garrido2016generalized}
Garrido, J., Genest, C. and Schulz, J. (2016) Generalized linear models for dependent frequency and severity of insurance claims. \emph{Insurance: Mathematics and Economics}, \textbf{70}, 205--215.

\bibitem[\protect\citeauthoryear{Goldburd, Khare, Tevet, and Guller}{Goldburd
  et~al.}{2020}]{goldburd2020glm}
Goldburd, M., Khare, A., Tevet, D. and Guller, D. (2020) \emph{Generalized Linear Models for Insurance Rating}, 2nd ed. CAS Monograph Series, No.~5. Arlington, VA: Casualty Actuarial Society. \url{https://www.casact.org/monograph/cas-monograph-no-5}.

\bibitem[\protect\citeauthoryear{Gschl{\"o}{\ss}l and Czado}{Gschl{\"o}{\ss}l
  and Czado}{2007}]{gschlossl2007spatial}
Gschl{\"o}{\ss}l, S. and Czado, C. (2007) Spatial modelling of claim frequency and claim size in non-life insurance. \emph{Scandinavian Actuarial Journal}, \textbf{2007}(3), 202--225.

\bibitem[\protect\citeauthoryear{{Highway Loss Data Institute}}{{Highway Loss
  Data Institute}}{2023}]{hldi2023compendium}
Highway Loss Data Institute (2023) Compendium of HLDI collision avoidance research. \emph{Highway Loss Data Institute Bulletin}, \textbf{40}(4).

\bibitem[\protect\citeauthoryear{{IPCC}}{{IPCC}}{2022}]{IPCC2022WGII}
IPCC (2022) \emph{Climate Change 2022: Impacts, Adaptation and Vulnerability. Contribution of Working Group II to the Sixth Assessment Report of the Intergovernmental Panel on Climate Change}. Cambridge and New York: Cambridge University Press.

\bibitem[\protect\citeauthoryear{Jiang and Wang}{Jiang and
  Wang}{2017}]{jiang2017error}
Jiang, G. and Wang, W. (2017) Error estimation based on variance analysis of $k$-fold cross-validation. \emph{Pattern Recognition}, \textbf{69}, 94--106.

\bibitem[\protect\citeauthoryear{J{\o}rgensen and Paes De~Souza}{J{\o}rgensen
  and Paes De~Souza}{1994}]{jorgensen1994fitting}
J{\o}rgensen, B. and Paes De Souza, M.C. (1994) Fitting Tweedie's compound Poisson model to insurance claims data. \emph{Scandinavian Actuarial Journal}, \textbf{1994}(1), 69--93.

\bibitem[\protect\citeauthoryear{Klugman, Panjer, and Willmot}{Klugman
  et~al.}{2012}]{klugman2012loss}
Klugman, S.A., Panjer, H.H. and Willmot, G.E. (2012) \emph{Loss Models: From Data to Decisions}, 4th ed. Hoboken, NJ: John Wiley \& Sons.

\bibitem[\protect\citeauthoryear{Kousky}{Kousky}{2019}]{kousky2019role}
Kousky, C. (2019) The role of natural disaster insurance in recovery and risk reduction. \emph{Annual Review of Resource Economics}, \textbf{11}(1), 399--418.

\bibitem[\protect\citeauthoryear{Kousky}{Kousky}{2022}]{kousky2022understanding}
Kousky, C. (2022) \emph{Understanding Disaster Insurance: New Tools for a More Resilient Future}. Washington, DC: Island Press.

\bibitem[\protect\citeauthoryear{Kr{\"a}mer, Brechmann, Silvestrini, and
  Czado}{Kr{\"a}mer et~al.}{2013}]{kramer2013total}
Kr{\"a}mer, N., Brechmann, E.C., Silvestrini, D. and Czado, C. (2013) Total loss estimation using copula-based regression models. \emph{Insurance: Mathematics and Economics}, \textbf{53}(3), 829--839.

\bibitem[\protect\citeauthoryear{Lemhadri, Ruan, Abraham, and
  Tibshirani}{Lemhadri et~al.}{2021}]{lemhadri2021lassonet}
Lemhadri, I., Ruan, F., Abraham, L. and Tibshirani, R. (2021) LassoNet: A neural network with feature sparsity. \emph{Journal of Machine Learning Research}, \textbf{22}(127), 1--29.

\bibitem[\protect\citeauthoryear{Lian, Yang, Wang, Shi, and Platt}{Lian
  et~al.}{2023}]{lian2023tweedie}
Lian, Y., Yang, A.Y., Wang, B., Shi, P. and Platt, R.W. (2023) A Tweedie compound Poisson model in reproducing kernel Hilbert space. \emph{Technometrics}, \textbf{65}(2), 281--295.

\bibitem[\protect\citeauthoryear{{NAIC}}{{NAIC}}{2020}]{naic2020predictive}
NAIC (2020) \emph{Regulatory Review of Predictive Models: White Paper}. Kansas City, MO: National Association of Insurance Commissioners, Casualty Actuarial and Statistical (C) Task Force. \url{https://content.naic.org/sites/default/files/CA-WP_0.pdf}.

\bibitem[\protect\citeauthoryear{Nesterov}{Nesterov}{1983}]{nesterov1983method}
Nesterov, Y. (1983) A method of solving a convex programming problem with convergence rate $O(1/k^2)$. \emph{Doklady Akademii Nauk SSSR}, \textbf{269}(3), 543--547.

\bibitem[\protect\citeauthoryear{Qian, Yang, and Zou}{Qian
  et~al.}{2016}]{qian2016tweedie}
Qian, W., Yang, Y. and Zou, H. (2016) Tweedie's compound Poisson model with grouped elastic net. \emph{Journal of Computational and Graphical Statistics}, \textbf{25}(2), 606--625.

\bibitem[\protect\citeauthoryear{Rodriguez, Perez, and Lozano}{Rodriguez
  et~al.}{2010}]{rodriguez2009sensitivity}
Rodriguez, J.D., Perez, A. and Lozano, J.A. (2010) Sensitivity analysis of $k$-fold cross validation in prediction error estimation. \emph{IEEE Transactions on Pattern Analysis and Machine Intelligence}, \textbf{32}(3), 569--575.

\bibitem[\protect\citeauthoryear{Shi, Feng, and Ivantsova}{Shi
  et~al.}{2015}]{shi2015dependent}
Shi, P., Feng, X. and Ivantsova, A. (2015) Dependent frequency--severity modeling of insurance claims. \emph{Insurance: Mathematics and Economics}, \textbf{64}, 417--428.

\bibitem[\protect\citeauthoryear{Tibshirani}{Tibshirani}{1996}]{tibshirani1996regression}
Tibshirani, R. (1996) Regression shrinkage and selection via the lasso. \emph{Journal of the Royal Statistical Society Series B: Statistical Methodology}, \textbf{58}(1), 267--288.

\bibitem[\protect\citeauthoryear{Wang and Zou}{Wang and
  Zou}{2021}]{wang2021honest}
Wang, B. and Zou, H. (2021) Honest leave-one-out cross-validation for estimating post-tuning generalization error. \emph{Stat}, \textbf{10}(1), e413.

\bibitem[\protect\citeauthoryear{Zhan and Yang}{Zhan and
  Yang}{2022}]{zhan2022profile}
Zhan, Z. and Yang, Y. (2022) Profile electoral college cross-validation. \emph{Information Sciences}, \textbf{586}, 24--40.

\bibitem[\protect\citeauthoryear{Zhang}{Zhang}{2013}]{zhang2013likelihood}
Zhang, Y. (2013) Likelihood-based and Bayesian methods for Tweedie compound Poisson linear mixed models. \emph{Statistics and Computing}, \textbf{23}, 743--757.

\bibitem[\protect\citeauthoryear{Zhang and Yang}{Zhang and
  Yang}{2015}]{zhang2015cross}
Zhang, Y. and Yang, Y. (2015) Cross-validation for selecting a model selection procedure. \emph{Journal of Econometrics}, \textbf{187}(1), 95--112.

\end{thebibliography}
\end{document}